\documentclass[aps,prd,twocolumn,preprintnumbers,floatfix,nofootinbib]{revtex4-2}
\pdfoutput=1
\usepackage[english]{babel}
\usepackage{graphicx,color}
\usepackage{bm}
\usepackage{times}
\usepackage{slashed}
\usepackage{multirow}
\usepackage[dvipsnames,svgnames]{xcolor}
\usepackage{slashed}
\usepackage{amsmath}
\usepackage{amsthm}
\usepackage{subfigure}
\usepackage{amsfonts}
\usepackage{amssymb}
\usepackage{hyperref}
\definecolor{bluencs}{rgb}{0.0, 0.53, 0.74}
\definecolor{darkcyan}{rgb}{0.0, 0.55, 0.55}
\definecolor{hanblue}{rgb}{0.27, 0.42, 0.81}
\definecolor{blue2}{RGB}{53, 56, 170}
\usepackage{makecell}
\newcommand{\orcid}[1]{\hspace{1mm}\href{https://orcid.org/#1}{\includegraphics[height=0.3cm,keepaspectratio]{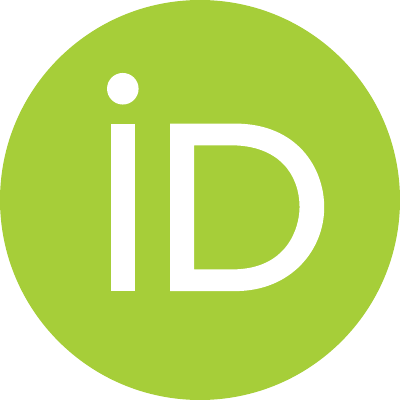}}}

\usepackage{tabularx}
\newcolumntype{Y}{>{\centering\arraybackslash}X}

\usepackage{enumitem}
\usepackage{booktabs}
\usepackage{makecell}      
\usepackage{siunitx}    
\usepackage{lipsum}   
\usepackage{adjustbox}       
\usepackage{graphicx}
\hypersetup{
	linktocpage=true,
	setpagesize=true,
	urlcolor=darkcyan,
	citecolor=darkcyan,
	linkcolor=darkcyan, 
	menucolor=cyan,
	colorlinks=true, 
	filecolor=darkcyan,
	citebordercolor=darkcyan,
	pdftitle={Exploring Potential Higgs Resonances at 650 GeV and 95 GeV in the 2HDM Type III},
	pdfsubject={Latex},
	pdfauthor={Benbrik, Boukidi, Moretti, Kahime, Rahili, Taki},
	pdfkeywords={BSM},
	unicode=true
}
\usepackage{xspace}
\graphicspath{{graphics/}}
\newcommand{\eqdot}{\,.}
\newcommand{\eqcomma}{\,,}
\newcommand{\ie}{i.e.~}

\newcommand{\Ztwo}{\ensuremath{{\mathbb{Z}_2}}\xspace}
\newcommand{\HiggsBounds}{\texttt{HiggsBounds-6}\xspace}
\newcommand{\HiggsSignals}{\texttt{HiggsSignals-3}\xspace}
\newcommand{\HiggsTools}{\texttt{HiggsTools}\xspace}
\newcommand{\ScannerS}{\texttt{ScannerS}\xspace}
\newcommand{\MG}{\texttt{MadGraph5\_aMC@NLO v2.6.5}\xspace}
\newcommand{\FeynRules}{\texttt{FeynRules}\xspace}

\newcommand{\gev}{\text{GeV}\xspace}
\newcommand{\tev}{\text{TeV}\xspace}
\newcommand{\fb}{\text{fb}\xspace}
\newcommand{\abm}{\text{ab}$^{-1}$\xspace}

\newcommand{\BP}[1]{\textsc{BP#1}}   

\newcommand{\BR}[1]{\ensuremath{\text{BR}(#1)}} 
\newcommand{\FSM}{\ensuremath{F_{\rm SM}}\xspace}

\usepackage[capitalize]{cleveref}

\newcommand{\be}{\begin{equation}}
\newcommand{\ee}{\end{equation}}
\newcommand{\bea}{\begin{eqnarray}}
\newcommand{\eea}{\end{eqnarray}}

\newcommand{\e}{Eq.}
\usepackage{xfrac}

\usepackage{capt-of}
\usepackage{bbding,pifont}
\definecolor{brilliantrose}{rgb}{1.0, 0.33, 0.64}
\definecolor{lawngreen}{rgb}{0.49, 0.99, 0.0}
\definecolor{magenta}{rgb}{1.0, 0.0, 1.0}
\makeatletter
\let\old@float\@float
\def\@float{\let\centering\relax\old@float}
\makeatother
\begin{document}
	
\title{Multi-Higgs Probes of the Two-Real-Singlet Model at a Muon Collider}

\author{S. El Handi\orcid{0009-0007-5501-1558}$^{1}$}
\email{s.elhandi@uiz.ac.ma}	
\author{A. Hmissou\orcid{0000-0002-2548-3403}$^{1}$}
\email{ayoub1hmissou@gmail.com}
\author{R. Jinani\orcid{0009-0000-2974-1134}$^{1}$}
\email{radyajina@gmail.com}
\author{M. Nassik\orcid{0000-0003-4577-0538}$^{1}$}
\email{m.nassik@uiz.ac.ma}
\author{H. Outalkadit\orcid{0009-0007-6998-8941}$^{1}$}
\email{hananeoutalkadit@gmail.com}
\author{L. Rahili\orcid{0000-0002-1164-1095}$^{1}$}
\email{l.rahili@uiz.ac.ma/rahililarbi@gmail.com}

\affiliation{$^1$Laboratory of Theoretical and High Energy Physics (LPTHE), Faculty of Sciences, Ibnou Zohr University, B.P 8106, Agadir, Morocco.}

\begin{abstract}
We investigate the Two-Real-Singlet Model (TRSM), an extension of the Standard Model (SM) by two real singlets with a spontaneously broken $\mathbb{Z}_2\otimes\mathbb{Z}_2^{\prime}$ symmetry, in which three CP-even scalars $h_{1,2,3}$ mix and can decay into one another through symmetric, asymmetric and cascade channels. We study the production of the heaviest state in $W^+W^-$ fusion at a $\sqrt{s}=3$ \tev muon collider (MuC), $\mu^+\mu^-\to \nu_\mu\bar{\nu}_\mu h_3$, followed by $h_3 \to h_1h_1, h_1h_2$ and $h_2h_2$, with $h_1$ identified with the observed Higgs boson. The parameter space is scanned thoroughly with \texttt{ScannerS} subject to theoretical requirements and the latest collider constraints implemented in \texttt{HiggsTools}. The production cross section reaches about $17$~\fb, and the Higgs-to-Higgs rates reach $\mathcal{O}(1$--$10)$~\fb, \ie $\mathcal{O}(10^3$--$10^4)$ events for $1$~\abm. We classify the signal into six topologies with four, six and eight SM particles in the final states; the triple- and quadruple-Higgs cascades $h_3 \to h_1 h_2 \to 3 h_1$ and $h_3 \to h_2 h_2 \to 4 h_1$ give rise to final states such as $4b\,2W$ and $6b$ with rates of $0.1$--$0.2$~\fb. Four benchmark points illustrate the kinematic regimes, one of which lies more than two orders of magnitude below the current LHC sensitivity while still yielding a $4W$ rate of $2$~\fb. A detector-level analysis shows that the $b\bar b\,\ell^+\ell^-+E_{T}^{\rm miss}$ and multi-$b$ final states reach statistical significances of $5.2$ and $5.3$, respectively, for $1$~\abm, demonstrating that a $3$~\tev MuC can directly probe the trilinear scalar couplings of the TRSM.
\end{abstract}
\maketitle
\section{Introduction}
\label{sec:intro}
The discovery of a scalar boson with a mass of about 125 \gev by the ATLAS \cite{ATLAS:2012yve} and CMS \cite{CMS:2012qbp} collaborations marked the culmination of decades of theoretical exploration in particle physics. Since then, the couplings of this state to the electroweak gauge bosons and to the third-generation fermions have been measured with a precision of $5\text{--}10\%$, in agreement with the Standard Model (SM) predictions \cite{ATLAS:2022vkf,CMS:2022dwd}. These measurements, however, probe only a small corner of the scalar sector. The shape of the Higgs potential, the self-interactions of the Higgs field and the possible existence of additional scalar states remain largely unexplored. At the same time, several open questions, such as the nature of dark matter (DM) \cite{ParticleDataGroup:2024cfk}, the dynamics of the electroweak phase transition and the stability of the electroweak vacuum, point towards an extended scalar sector.

Among the possible extensions, the addition of gauge-singlet scalars is particularly economical, as they carry no SM gauge charge and cannot couple directly to fermions through renormalisable operators. They communicate with the visible sector only through the Higgs portal and, once they acquire vacuum expectation values ({\it vev}s), mix with the Higgs doublet. The Two Real Singlet Model (TRSM)~\cite{Robens:2019kga} extends the SM of particle physics by two real scalar fields $S$ and $X$, each transforming as a singlet, $(\mathbf{1},\mathbf{1})_0$, under the SM gauge group $SU(3)_c\times SU(2)_L\times U(1)_Y$, and odd under separate discrete symmetries $\mathbb{Z}_2\otimes\mathbb{Z}_2^{\prime}$~\cite{Ahriche:2013vqa}. In doing so, it is arguably one of the simplest frameworks beyond the SM (BSM) scalar sector that nevertheless leads to a rich phenomenology. In particular, it provides a minimal framework for additional scalar resonances with non-trivial mixing among three CP-even states. Furthermore, it offers interesting possibilities for studying the electroweak phase transition, rendering it strongly first order~\cite{Profumo:2007wc,Curtin:2014jma,Kotwal:2016tex,Karkout:2024ojx}, as required for electroweak baryogenesis~\cite{Espinosa:2011ax}, and its potential gravitational-wave signatures. The additional singlets can also soften the fine-tuning of the Higgs mass, and the naturalness implications of the TRSM have been investigated in~\cite{aali:2020tgr}. Moreover, when one of the discrete symmetries remains unbroken, the corresponding singlet constitutes a viable DM candidate~\cite{Silveira:1985rk,McDonald:1993ex,Burgess:2000yq,Arhrib:2018eex,Basak:2021tnj}.

In contrast to the single singlet extension, the TRSM contains three mutually interacting scalars: in addition to the symmetric decays $h_a \to h_b h_b$, it features the asymmetric decay $h_3 \to h_1 h_2$ and the cascades $h_3 \to h_1 h_2 \to h_1 h_1 h_1$ and $h_3 \to h_2 h_2 \to h_1 h_1 h_1 h_1$, which lead to genuinely new multi-Higgs signatures~\cite{Robens:2019kga,Papaefstathiou:2020lyp}. Benchmark planes highlighting these signatures have been proposed~\cite{Robens:2019kga,Robens:2022nnw} and have been used by the LHC collaborations to interpret searches for resonant scalar-pair production~\cite{CMS:2022suh,CMS:2024phk}. More recently, the region with a light singlet-like scalar has been studied in detail~\cite{Desai:2026uyd}, and dedicated tools have been developed to map the maximal rates of the TRSM signatures~\cite{Robens:2026dwz}.

At the LHC, the additional scalars are produced dominantly through gluon fusion, with cross sections suppressed by the squared doublet admixture $\kappa_a^2$, which the Higgs signal strength measurements limit to a few per cent. Their multi-Higgs final states then suffer from large QCD backgrounds and combinatorial ambiguities \cite{ATLAS:2023tkl,CMS:2023boe}. A multi-TeV muon collider (MuC)~\cite{Delahaye:2019omf,Long:2020wfp,AlAli:2021let,Black:2022cth,Accettura:2023ked,InternationalMuonCollider:2024jyv} offers a qualitatively different environment. At center-of-mass energies of a few TeV, the electroweak gauge bosons radiated by the incoming muons behave effectively as partons \cite{Han:2020uid}, and vector boson fusion (VBF)~\cite{Buttazzo:2018qqp}, in particular $W^+W^-$ fusion, becomes the dominant production mechanism of neutral scalars~\cite{Costantini:2020stv,Han:2020pif}, and has been exploited to probe extended scalar sectors at a MuC~\cite{Han:2021udl,Arhrib:2026xhv}. Its cross section grows logarithmically with the collision energy, whereas $s$-channel processes decrease as $1/s$. The absence of coloured initial states and the large invariant mass carried away by the forward neutrinos provide a clean signature. Since the couplings of each TRSM scalar to the weak gauge bosons are those of the SM Higgs boson rescaled by $\kappa_a$, the production rate is controlled by a single mixing parameter, while the decays of the produced state give direct access to the trilinear scalar couplings and hence to the parameters of the scalar potential.

In this work we study the production of the heaviest TRSM scalar in $W^+W^-$ fusion at a MuC with $\sqrt{s}=3$~\tev, 
\begin{equation}
\label{eq:process}
\begin{aligned}
&\mu^+\mu^- \to \nu_\mu \bar\nu_\mu\,W^{+*}W^{-*} \to \nu_\mu \bar\nu_\mu\,h_3 \eqcomma \\
& h_3 \to h_1h_1,\;h_1h_2,\;h_2h_2\eqcomma
\end{aligned}
\end{equation}
with the lightest state identified with the observed Higgs boson, $h_1 \equiv h_{125}$. 

\begin{figure}[!h]
\hspace*{1.5cm}
\includegraphics[width=0.55\columnwidth]{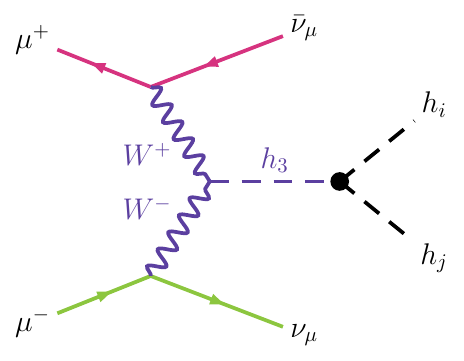}
\caption{Feynman diagram for the production of $h_3$ through $W^+W^-$ fusion at a MuC, $\mu^+\mu^- \to \nu_\mu \bar\nu_\mu h_3$, followed by the Higgs-to-Higgs decay $h_3 \to h_ih_j$, with $i,j=1,2$. The black dot denotes the trilinear scalar coupling $\lambda_{3ij}$.}
\label{fig:fig1}
\end{figure}

The leading contribution to this process proceeds through $W^+W^-$ fusion, as illustrated in Fig.~\ref{fig:fig1}, where the produced $h_3$ subsequently decays into a pair of lighter scalars.

We perform a scan of the parameter space using the latest public version of \ScannerS~\cite{Muhlleitner:2020wwk}, apply the most recent LHC constraints with \HiggsTools~\cite{Bahl:2022igd}, and compute the production cross section with \MG~\cite{Alwall:2014hca} using the TRSM model implementation for every allowed point. We classify the signal into six topologies, according to whether $h_2$ decays into SM particles or into a pair of $h_1$, and determine the complete set of resulting SM final states. 

The rest of the paper is organised as follows : in Section.~\ref{sec:model} we review the TRSM, focusing on the scalar potential and the Higgs mass spectrum. The theoretical and experimental constraints, together with the parameter scan, are described in Section.~\ref{sec:constraints-scan}. In Section.~\ref{sec:results}, we present our results for the production cross sections, decay patterns, signal topologies, and SM final states, along with four benchmark points. Section.~\ref{sec:analysis} outlines the signal\text{--}background analysis, and finally, we draw our conclusion in Section.~\ref{sec:conc}.

\section{TRSM in a nutshell}
\label{sec:model}
The TRSM adds two real singlet degrees of freedom, $S_1 \equiv S$ and $S_2 \equiv X$, to
the SM doublet $H$. In order to reduce the number of free parameters, two discrete \Ztwo symmetries are imposed,
\begin{equation}
\begin{aligned}
\Ztwo^{S_1}:\quad & S_1 \to -S_1 \eqcomma\ S_2 \to S_2 \eqcomma\ H \to H \eqcomma \\
\Ztwo^{S_2}:\quad & S_2 \to -S_2 \eqcomma\ S_1 \to S_1 \eqcomma\ H \to H \eqdot
\end{aligned}
\label{eq:Z2syms}
\end{equation}
The most general renormalizable scalar potential invariant under $ \Ztwo^{S_1}\otimes\Ztwo^{S_2}$ is
\begin{equation}
\begin{aligned}
V & = \mu_{H}^2 H^\dagger H + \lambda_{H} {(H^\dagger H)}^2  \\
& + \mu_{1}^2 S_1^2 + \lambda_1 S_1^4
+ \mu_{2}^2 S_2^2 + \lambda_2 S_2^4                                              \\
& + \lambda_{3} S_1^2 S_2^2 + \lambda_{4} H^\dagger H S_1^2
+ \lambda_{5} H^\dagger H S_2^2 \eqcomma
\end{aligned}
\label{eq:TRSMpot}
\end{equation}
where all coefficients are real, so that the scalar potential contains nine parameters.\\
The Higgs multiplets are parameterised as
\begin{equation}
H = \begin{pmatrix} G^+\\\frac{v + \phi_h + i G^0}{\sqrt{2}}\end{pmatrix}\eqcomma\quad
S_1 = \frac{v_S + \phi_1}{\sqrt{2}}\eqcomma \quad
S_2 = \frac{v_X + \phi_2}{\sqrt{2}}\eqcomma
\label{eq:fields_config1}
\end{equation}
where $v \simeq246$~\gev is the SM {\it vev} and $v_{S,X}$ are the singlet ones. Requiring the potential to be minimised at $(v,v_S,v_X)$ yields 
\begin{align}
- 2 \mu_{H}^2 & = 2 \lambda_{H} v^2  + \lambda_{4} v_S^2 + \lambda_{5} v_X^2    \\
- 2 \mu_{1}^2  & = 2 \lambda_{1} v_S^2  + \lambda_{3} v_X^2 + \lambda_{4} v^2       \\
- 2 \mu_{2}^2  & = 2 \lambda_{2} v_X^2  + \lambda_{3} v_S^2 + \lambda_{5} v^2 \eqdot
\end{align}
Depending on the singlet {\it vev}s, different phases of the model can be realised. In particular, if the {\it vev} of one singlet vanishes, the corresponding field becomes stable and can constitute a DM candidate. In this case, the phenomenology of the two visible scalars is very similar to that of the real-singlet extension~\cite{OConnell:2006rsp,Chen:2014ask,Robens:2015gla,Robens:2016xkb,Lewis:2017dme,Ilnicka:2018def}. Throughout this work we consider the \emph{broken phase}, $v_S,v_X \neq0$, which leads to the richest collider phenomenology: both \Ztwo symmetries are spontaneously broken\footnote{The spontaneous breaking of discrete symmetries leads to the formation of domain walls in the early Universe. This can be avoided by a small explicit breaking of the \Ztwo symmetries or by inflation after breaking, neither of which affects the collider phenomenology discussed here.} and the three fields $\phi_{h,1,2}$ mix.

The mass eigenstates are obtained through an orthogonal rotation,
\begin{equation}
\begin{pmatrix}
h_1 \\ h_2\\ h_3
\end{pmatrix} = \mathcal{R} \begin{pmatrix}
\phi_h \\ \phi_1 \\ \phi_2
\end{pmatrix}\eqcomma
\qquad M_1 \le M_2 \le M_3 \eqcomma
\label{eq:mixing}
\end{equation}
parametrised by three mixing angles $\theta_{hS}$, $\theta_{hX}$, $\theta_{SX}$ lying within $[-\pi/2, \pi/2]$ as~\cite{Robens:2019kga} 
\begin{equation}
\label{eq:RotMat}
\mathcal{R} = 
\left(
\begin{array}{ccc}
c_1 c_2 & -s_1 c_2  & -s_2 \\
s_1 c_3-c_1 s_2 s_3 & c_1 c_3 + s_1 s_2 s_3 & -c_2 s_3 \\
c_1 s_2 c_3 + s_1 s_3  & c_1 s_3 - s_1 s_2 c_3 & c_2 c_3
\end{array}
\right)\eqdot
\end{equation}
with $s_1 \equiv \sin\theta_{hS}$, $s_2 \equiv \sin\theta_{hX}$, $s_3 \equiv \sin\theta_{SX}$ and $c_i$ defined analogously. This is the convention implemented in \ScannerS. Accordingly, the nine parameters of the potential can be traded for the three masses, the three mixing angles and the three {\it vev}s
\begin{equation}
\begin{aligned}
\lambda_{H}  & =\frac{1}{2 v^2} \sum_{i=1}^{3} M_i^2 R_{i1}^2\eqcomma         &
\lambda_{3}    & =\frac{1}{v_S v_X} \sum_{i=1}^{3} M_i^2 R_{i2} R_{i3}\eqcomma     \\
\lambda_{1}  & =\frac{1}{2 v_S^2} \sum_{i=1}^{3} M_i^2 R_{i2}^2\eqcomma    &   
\lambda_{4} & =\frac{1}{v v_S} \sum_{i=1}^{3} M_i^2 R_{i1} R_{i2}\eqcomma   \\
\lambda_{2}  & =\frac{1}{2 v_X^2} \sum_{i=1}^{3} M_i^2 R_{i3}^2\eqcomma   &
\lambda_{5} & =\frac{1}{v v_X} \sum_{i=1}^{3} M_i^2 R_{i1} R_{i3}\eqdot
\end{aligned}\label{eq:TRSMlams}
\end{equation}
Identifying the lightest state with the observed Higgs boson, $M_1=125.09$~\gev, and fixing $v=246$~\gev leaves seven free parameters,
\begin{equation}
\label{eq:TRSMpars}
\mathcal{P} = \{M_2 \eqcomma\ M_3 \eqcomma \theta_{hS} \eqcomma \theta_{hX} \eqcomma \theta_{SX} \eqcomma v_S \eqcomma v_X\} \eqdot
\end{equation}

Since the singlets have no gauge or Yukawa interactions, all couplings of $h_a$ to SM fermions and gauge bosons are those of a SM Higgs boson of the same mass rescaled by the doublet component,
\begin{equation}
\label{eq:kappa}
\kappa_a \equiv \mathcal{R}_{a1} \eqcomma \qquad  \kappa_1^2 + \kappa_2^2 + \kappa_3^2 = 1 \eqdot
\end{equation}
Consequently, any production cross section and any partial width of $h_a$ into SM particles equals that of a SM-like Higgs boson of mass $M_a$ multiplied by $\kappa_a^2$. The trilinear couplings $\lambda_{abc}$ that govern the Higgs-to-Higgs decays, defined such that the Feynman rule of the $h_a h_b h_c$ vertex is $-i\lambda_{abc}$, take the form~\cite{Robens:2019kga}
\begin{align}
\label{eq:trilinear}
\lambda_{abb} & = \Big( \sum_{j}\frac{ \mathcal{R}_{aj} \mathcal{R}_{bj}^2 }{v_j} \Big) \big( M_a^2+2M_b^2 \big) \eqcomma\nonumber   \\
\lambda_{abc} & = \Big( \sum_{j}\frac{ \mathcal{R}_{aj} \mathcal{R}_{bj} \mathcal{R}_{cj} }{v_j} \Big) \big( M_a^2 + M_b^2 + M_c^2 \big) \eqcomma
\end{align}
with $v_j = (v,v_S,v_X)$ and $a \neq b \neq c$ in the second line. The corresponding decay widths are
\begin{equation}
\label{eq:Ghh}
\Gamma(h_a \to h_b h_c) = \frac{\lambda_{abc}^2}{16 \pi M_a^3}\,\frac{\sqrt{\lambda(M_a^2,M_b^2,M_c^2)}}{1+\delta_{bc}} \eqcomma
\end{equation}
where $\lambda(x,y,z)=x^2+y^2+z^2-2(xy+xz+yz)$. For the heaviest state, the three Higgs-to-Higgs channels $h_3 \to h_1h_1$, $h_1h_2$ and $h_2h_2$ are controlled by $\lambda_{311}$, $\lambda_{312}$ and $\lambda_{322}$, respectively, and the cascade $h_2 \to h_1h_1$ by $\lambda_{211}$.

\section{Applied constraints and parameter scan}
\label{sec:constraints-scan}
\subsection{Constraints}
As for any BSM extension, the parameter space of the TRSM is constrained by both theoretical and experimental considerations. From a theoretical perspective, three main conditions must be satisfied: 
\begin{itemize}
\item Perturbativity of the interactions \cite{Robens:2019kga}.
\item Boundedness from below (BFB)\footnote{At tree level, the broken-phase vacuum is the global minimum of the potential.} \cite{Kannike:2012pe}.
\item Unitarity of the $\mathcal{S}$-matrix \cite{Robens:2019kga}.
\end{itemize}

On the experimental side, searches for additional scalars at LEP, the Tevatron and the LHC are imposed with the \HiggsBounds module of \HiggsTools~\cite{Bahl:2022igd,Bechtle:2020pkv,CMS:2024ulc}, which for each scalar selects the most sensitive search and requires the ratio of the predicted rate to the observed $95\%$ C.L. limit to be smaller than one. The compatibility with the measured properties of the $125$~\gev Higgs boson is tested with the \HiggsSignals module~\cite{Bechtle:2020uwn}, which provides a $\chi^2_{125}$ for each parameter point. We retain the points satisfying 
\begin{equation}
\Delta\chi^2_{125} = \chi^2_{125}-\chi^2_{125,\min} \le 6.18 \eqcomma
\end{equation}
corresponding to the $2\sigma$ region for two degrees of freedom, where $\chi^2_{125,\min}=159.8$ is the minimum over the scan. For every point, the input to \HiggsTools consists of the masses, the effective couplings $\kappa_a=\mathcal{R}_{a1}$ to all fermions and weak gauge bosons, and the total widths and branching ratios of $h_{1,2,3}$ computed by \ScannerS, including the Higgs-to-Higgs decays.

Last but not least, the electroweak precision observables (EWPOs) are taken into account through the oblique parameters $S$, $T$ and $U$~\cite{Peskin:1990zt,Peskin:1991sw,Grimus:2008nb}. Although the singlets do not contribute at tree level, they modify $S$ and $T$ at one loop through the mixing of Eq.~(\ref{eq:RotMat}). The TRSM contributions are computed following \cite{Grimus:2008nb} and, assuming $\Delta U=0$, are required to agree with the global fit~\cite{ParticleDataGroup:2024cfk} at the $95\%$ C.L. for two degrees of freedom, $\chi^2_{ST}\le 6.18$, where
\begin{eqnarray}
\chi^2_{\rm ST} &=&\frac{1}{1 - \rho_{ST}^2} \Big[ \frac{(S - S_{\rm exp})^2}{\sigma_S^2}+\frac{(T - T_{\rm exp})^2}{\sigma_T^2} \nonumber\\
&-& \frac{2 \rho_{ST}(S - S_{\rm exp})(T - T_{\rm exp})}{\sigma_S \sigma_T}\Big] \eqcomma
\end{eqnarray}
with 
$$
S_{\rm exp} = -0.05\pm0.07,\,
T_{\rm exp} = 0.00\pm0.06\,\,\text{and}\,\,
\rho_{ST} = 0.93 \eqdot
$$
%

%
\subsection{Parameter scan and signal cross section}
\label{sec:scan}
The parameter scan of \e~(\ref{eq:TRSMpars}) is sampled with \ScannerS within the ranges listed in Table~\ref{tab:par-scan}, 
\begin{table}[!h]
\centering
\makebox[\columnwidth]{%
\begin{tabular}{c|c|c|c}
\Xhline{0.8pt} 
\addlinespace[0pt]
$M_2$ & $M_3$ & $\theta_{hS},\,\theta_{hX},\,\theta_{SX}$ & $v_S,\,v_X$ \\
\Xhline{0.8pt} 
$[130,\,10^3]$ & $[130,\,10^3]$ & $[-\pi/2,\,\pi/2]$ & $[0.01,\,1.5]$  \\
\Xhline{0.8pt} 
\addlinespace[0pt]
\end{tabular}%
}
\caption{Scan ranges of the TRSM input parameters (masses in GeV and vevs in TeV).}
\label{tab:par-scan}
\end{table}
with $M_1=125.09$~\gev fixed.

Besides imposing the theoretical requirements discussed above, \ScannerS also computes the widths and branching ratios of the three scalars, allowing us to map all possible relevant phenomenology in the allowed parameter space. Overall, about $92\%$ of the points passing the theoretical constraints and oblique parameters are allowed by \HiggsBounds, and \HiggsSignals subsequently excludes about $38\%$ of these, so that about $57\%$ of the initial sample satisfy all the constraints. All the results below are based on these points.
\begin{figure}[!h]
\hspace*{0.2cm}
\includegraphics[width=0.9\columnwidth]{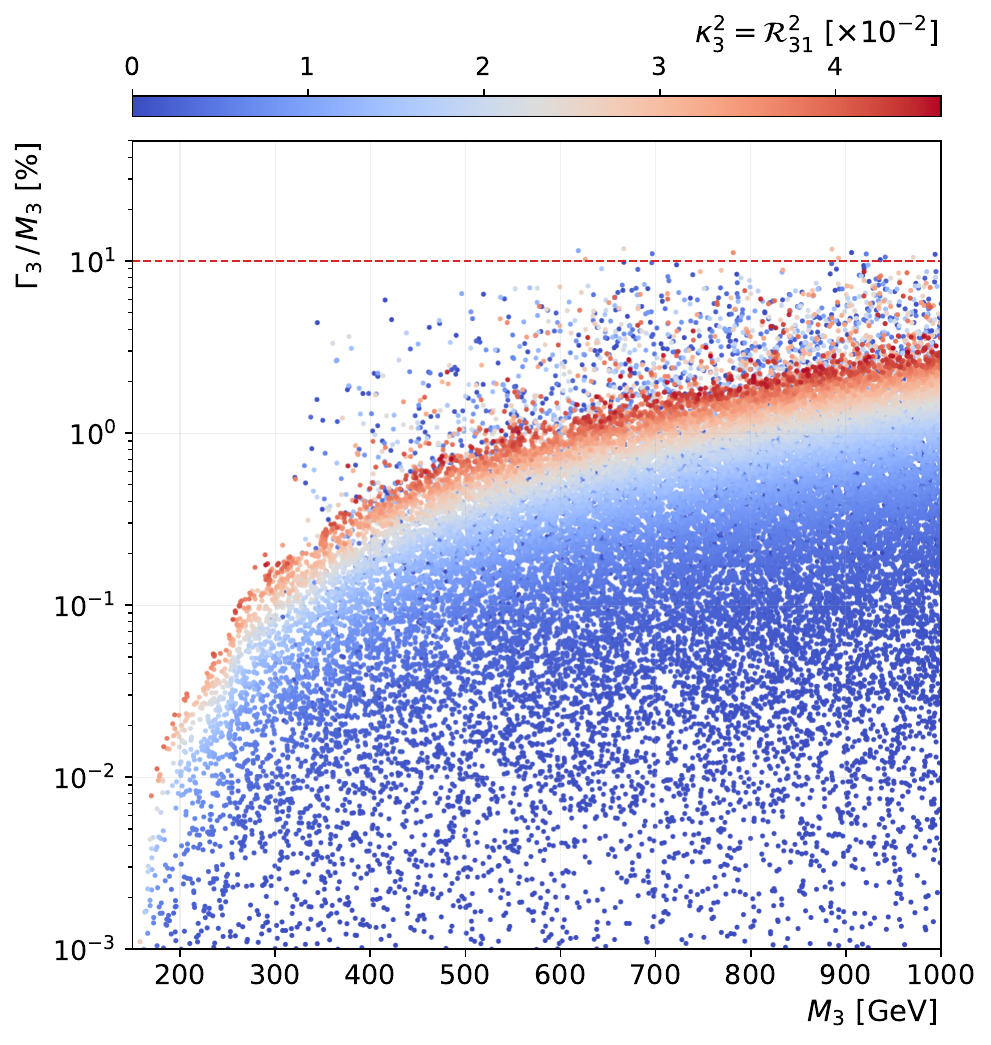}	
\caption{Total width of $h_3$ relative to its mass. The colour code indicates $\kappa_3^2$.}
\label{fig:fig2}
\end{figure}

For each allowed point we compute $\sigma_3=\sigma(\mu^+\mu^- \to \nu_\mu \bar \nu_\mu h_3)$ at leading order with \MG, at $\sqrt{s}=3$~\tev. To this end, the TRSM has been implemented in \FeynRules~\cite{Alloul:2013bka} to generate the corresponding UFO output. Subsequently, for each point, the parameter card\footnote{Initial-state radiation and the beam-energy spread of the muons are neglected.} is filled with the masses, mixing angles and {\it vev}s obtained from \ScannerS, so that the $h_3W^+W^-$ coupling, $\kappa_3\,g\,m_W$ with $\kappa_3=\mathcal{R}_{31}$, follows directly from the mixing matrix of \e~(\ref{eq:RotMat}). By construction, 
\begin{equation}
\label{eq:sigma3}
\sigma_3=\kappa_3^2\,\sigma_{\rm SM}(\nu_\mu \bar \nu_\mu h)\big|_{m_h=M_3} \eqcomma
\end{equation}
which we have verified for all points (see Ref.~\cite{Han:2020pif} for the SM Higgs boson produced in $W^+W^-$ fusion at a multi-TeV MuC). Furthermore, the narrow width approximation is adopted for evaluating the signal rates, which is justified since $\Gamma_3/M_3 < 10\%$ for almost all allowed points, as depicted in Fig.~\ref{fig:fig2}.

\section{Numerical results and discussion}
\label{sec:results}
\subsection{Production and decays of $h_3$}
\begin{figure}[!ht]
\hspace*{0.2cm}
\includegraphics[width=0.9\columnwidth]{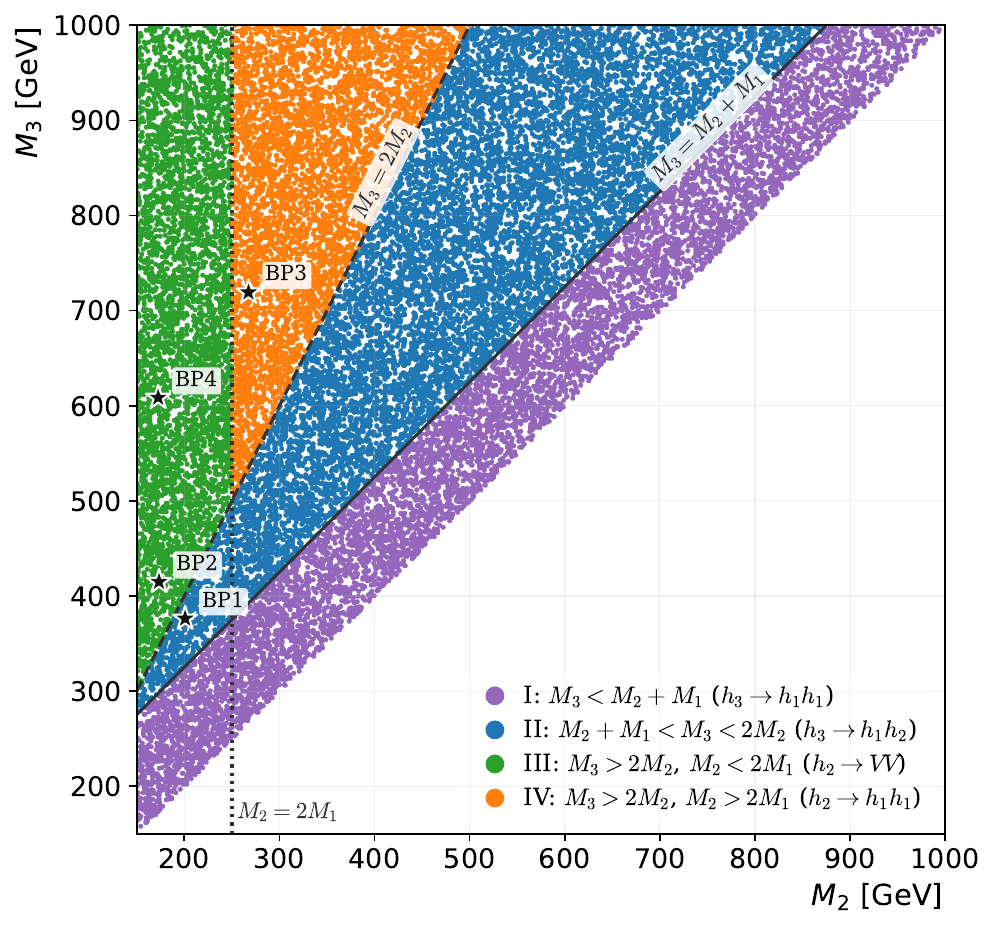}	
\caption{Allowed points in the $(M_2,M_3)$ plane, coloured according to the kinematic regimes $\text{I--IV}$ defined in the text. The lines indicate the thresholds $M_3=2M_2$ (dashed), $M_3=M_1+M_2$ (solid) and $M_2=2M_1$ (dotted), while the stars indicate the selected \BP{s}, described in detail in Table~\ref{tab:bp_inputs}.}
\label{fig:fig3}
\end{figure}

The masses $M_2$ and $M_3$ determine which Higgs-to-Higgs decays of $h_3$ are kinematically open. Accordingly, in order to illustrate this point, we divide the $(M_2,M_3)$ plane into four kinematic regimes, while selecting four benchmark points (BPs) among the allowed points, as shown in Fig.~\ref{fig:fig3}:
\begin{itemize}[align=left, leftmargin=2.6em, labelwidth=2.2em,labelsep=0.2em]
\item [(I):] $2M_1 < M_3 < M_1 + M_2$ where only $h_3 \to h_1h_1$ is open. Here, we do not consider any point since this signature is already present in the single-singlet extension of the SM~\cite{Chen:2014ask}.
\item [(II):] $M_1 + M_2 < M_3 < 2M_2$: $h_3 \to h_1h_1$ and $h_1h_2$. The point \BP1 is selected in this region since it maximises $\sigma_3 \times \BR{h_3 \to h_1h_2}$, \ie the most favourable case for the asymmetric decay alone\footnote{The asymmetric decay $h_3 \to h_1h_2$ is kinematically open for most of the viable parameter space, and is not confined to a fine-tuned region.};
\item [(III):] $2M_2 < M_3$, $M_2 < 2M_1$: all three channels, with $h_2$ decaying into SM particles. Most importantly here, we select \BP2 for which the three channels $h_1h_1$, $h_1h_2$ and $h_2h_2$ are simultaneously sizeable, rather than points dominated by a single channel.
\item [(IV):] $2M_2 < M_3$, $M_2 > 2M_1$: all three channels, with the cascade $h_2 \to h_1h_1$ open. We adopt here the same criterion as \BP2 for considering \BP3.
\end{itemize}
The last reference point, \BP4, which falls in regime (III), illustrates the complementarity with the LHC. In fact, such point maximises the total Higgs-to-Higgs rate, $\sum\limits_{ij}\sigma_3 \times \BR{h_3 \to h_ih_j}$, among the points for which the predicted rates in the most sensitive LHC searches lie at least two orders of magnitude below the observed limits, $\sigma/\sigma^{\rm obs}_{95\%}<10^{-2}$, for both $h_2$ and $h_3$.
\begin{figure}[!ht]
\hspace*{0.2cm}
\includegraphics[width=0.9\columnwidth]{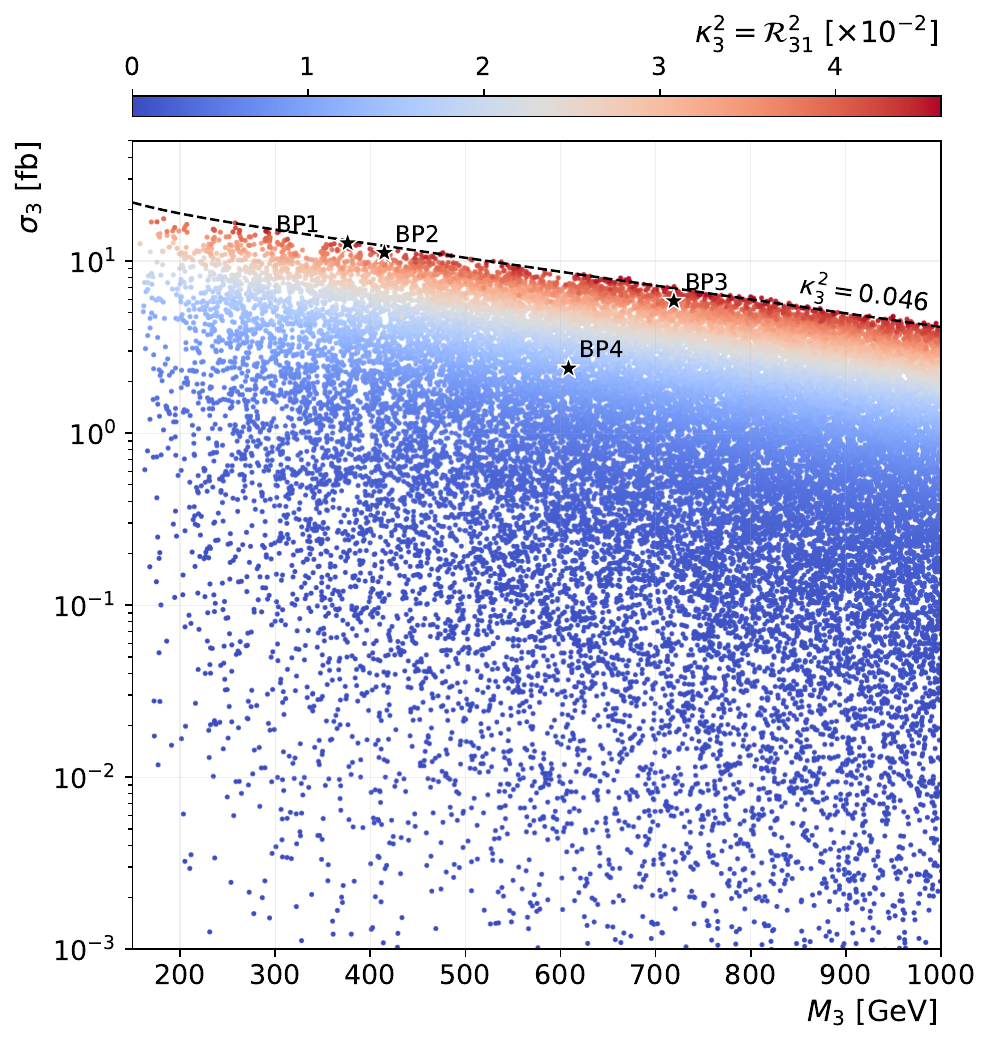}	
\caption{Production cross section $\sigma_3$ as a function of $M_3$ at $\sqrt{s}=3$~\tev for the allowed parameter space. The colour code indicates the admixture $\kappa_3^2$, and the dashed line corresponds to the maximal value $\kappa_3^2=0.046$ allowed by the Higgs signal strength measurements.}
\label{fig:fig4}
\end{figure}

Fig.~\ref{fig:fig4} shows $\sigma_3$ as a function of $M_3$. Since $h_3$ couples to the weak gauge bosons only through its doublet component, $\sigma_3$ scales with $\kappa_3^2$, which explains the strong vertical spread of the points at fixed $M_3$: the cross section spans several orders of magnitude, from below $10^{-3}$~\fb up to about $17$~\fb. The upper edge of the distribution is sharply delimited by the maximal allowed admixture, $\kappa_3^2=0.046$ (dashed line), and decreases only slowly with the mass, from about $17$~\fb at $M_3 \simeq 200$~\gev to slightly below $10$~\fb at $M_3 \simeq 1$~\tev, a characteristic feature of $W^+W^-$ fusion at a multi-TeV lepton collider. 

\begin{figure*}[!t]
\hspace*{-0.1cm}
\includegraphics[width=1.02\textwidth]{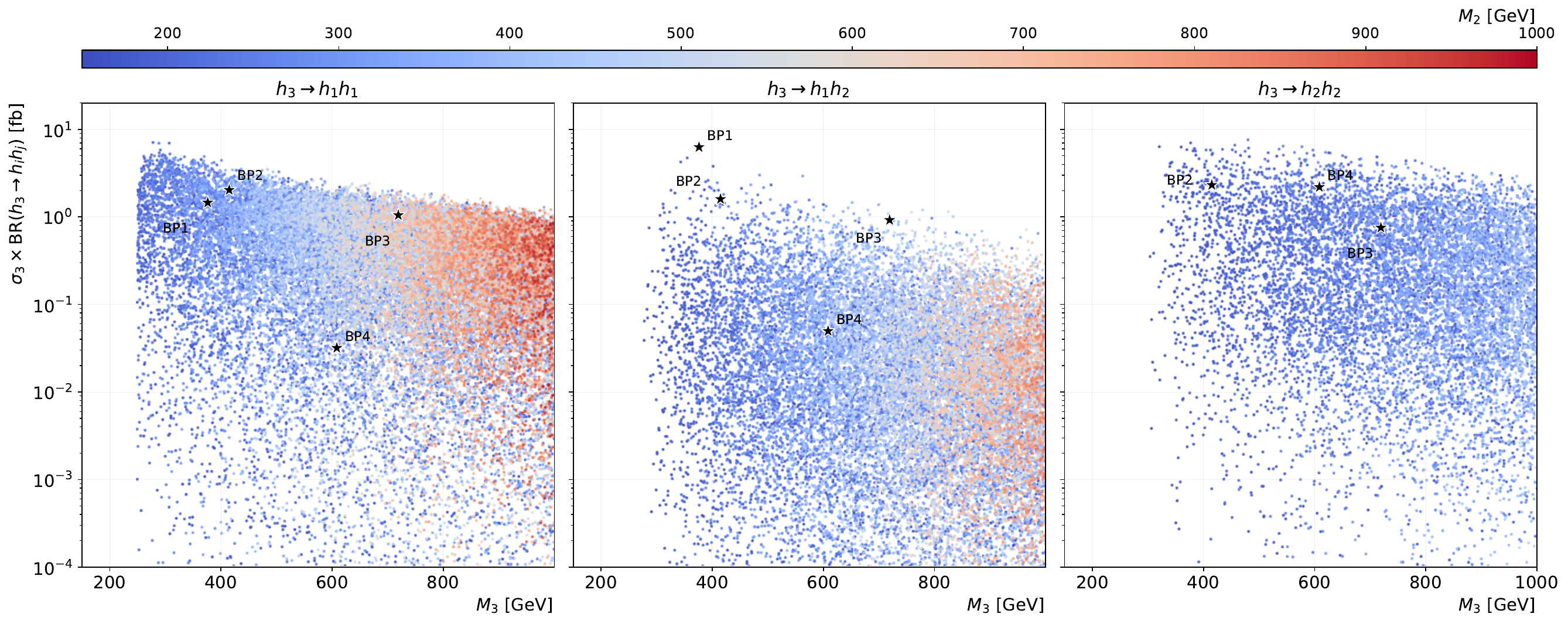}
\caption{Higgs-to-Higgs rates $\sigma_3\times\BR{h_3\to h_ih_j}$ at $\sqrt{s}=3$~TeV as a function of $M_3$, for $h_3\to h_1h_1$ (left), $h_1h_2$ (middle) and $h_2h_2$ (right). The colour code indicates $M_2$. In all three panels the BPs are shown as stars.}
\label{fig:fig5}
\end{figure*}

However, while the total rate is a convenient criterion for selecting \BP{s}, the experimental signatures are determined by the individual decay channels, each of which leads to distinct final states. Fig.~\ref{fig:fig5} therefore decomposes the Higgs-to-Higgs signal into its three channels, $\sigma_3 \times \BR{h_3 \to h_ih_j}$, as a function of $M_3$, with the colour code indicating $M_2$. The three channels exhibit markedly different patterns. 

The $h_1h_1$ channel is kinematically open for almost all points and therefore provides a universal baseline. In regime (I) and (II), its branching ratio is close to $1/4$, as expected from the Goldstone equivalence theorem in the heavy-mass limit, while it drops to about $0.14$ in regime (III) and (IV), where the $h_2h_2$ channel competes. The rate reaches $6.8$~\fb, with a median of $0.23$~\fb, and about two-thirds of the points exceed $0.1$~\fb, \ie $100$ signal events for  $1$~\abm. The dependence on $M_2$ is clearly visible: at large $M_3$, the highest rates are achieved for heavy $h_2$, for which the competing channels are closed and the full $h_1h_1$ branching ratio is retained.

In contrast, the $h_1h_2$ channel, although open for about $70\%$ of the points, is strongly suppressed: its branching ratio is typically at the percent level, and only $14\%$ of the points exceed $0.1$~\fb. Large rates are confined to a narrow region of regime (II) with a light $h_2$, where they can nevertheless reach $6.3$~\fb, as illustrated by \BP1. This channel is therefore not generic, but it offers a distinctive asymmetric signature in specific corners of the parameter space.

Finally, the $h_2h_2$ channel opens only in regimes (III) and (IV), but there it dominates the Higgs-to-Higgs decays, accounting for about two-thirds of the total rate. It yields the largest rates of the three channels, up to $7.3$~\fb, with $15\%$ of the open points above $1$~\fb. These points are all concentrated at $M_2 \lesssim 460$~\gev, since a light $h_2$ lowers the $2M_2$ threshold to values of $M_3$ where the production cross section is largest. Depending on the $h_2$ decays, this channel leads either to multi-boson final states ($h_2 \to VV$, regime (III)) or to multi-Higgs final states with up to four $h_1$ ($h_2 \to h_1h_1$, regime (IV)).

Equally important, the rate in each $h_ih_j$ channel is ultimately controlled by the corresponding trilinear coupling, as follows from Eq.~(\ref{eq:Ghh}). Quantitatively, over the allowed points, the normalised couplings span $|\lambda_{311}|/v \simeq 0.01 \text{--} 2.8$, $|\lambda_{312}|/v \simeq 0.002 \text{--} 1.6$ and $|\lambda_{322}|/v \simeq 0.02 \text{--} 10$, and the rates of the three channels are strongly correlated with them, as shown in Appendix~\ref{app:couplings}. The comparatively small values of $|\lambda_{312}|$ account for the suppression of the $h_1h_2$ channel discussed above. Consequently, a measurement of the three rates at a MuC, combined with a determination of $\kappa_3^2$ from the production cross section, in the spirit of the precision Higgs-coupling studies~\cite{Han:2020pif}, would constrain $\lambda_{311}$, $\lambda_{312}$ and $\lambda_{322}$ and, through Eq.~(\ref{eq:trilinear}), the structure of the scalar potential.
\begin{table}[!hb]
\centering
\setlength\tabcolsep{9.75pt}
{\footnotesize
\begin{tabular}{ccccc}
\Xhline{0.8pt} 
\addlinespace[0pt]
  & \BP1 & \BP2 & \BP3 & \BP4 \\
\Xhline{0.8pt} 
\addlinespace[0pt]
Regime &  (II) &  (III)  &  (IV)  &  (III) \\
\Xhline{0.8pt} 
\addlinespace[1.2pt]
\hline
$M_2$ & $200.88$ & $173.48$ & $267.49$ & $172.55$ \\
\hline
$M_3$  & $376.26$  & $414.92$  & $719.20$  & $608.49$  \\
\hline\hline
$\theta_{hS}$ & $0.1511$ & $-0.1369$ & $-0.1073$ & $-0.0961$ \\
\hline
$\theta_{hX}$ & $-0.1541$ & $0.1532$ & $0.1682$ & $0.0646$ \\
\hline
$\theta_{SX}$ & $-0.9397$ & $-0.9277$ & $-0.7446$ & $-1.1935$ \\
\hline\hline
$v_S$ & $426.70$ & $332.77$ & $203.41$ & $285.74$ \\
\hline
$v_X$ & $79.65$ & $208.53$ & $286.50$ & $78.01$ \\
\hline\hline
$\kappa_{1}$ & $0.9769$ & $0.9790$ & $0.9802$ & $0.9933$ \\
\hline
$\kappa_{2}$ & $-0.0337$ & $0.0391$ & $0.0341$ & $0.0244$ \\
\hline
$\kappa_{3}$ & $-0.2110$ & $0.1999$ & $0.1950$ & $0.1128$ \\
\hline\hline
$\Gamma_{3}$ & $2.43$ & $2.80$ & $13.81$ & $35.09$ \\
\hline
$\sigma_{3}$ & $12.71$ & $11.16$ & $5.85$ & $2.38$ \\
\Xhline{0.8pt} 
\end{tabular}
}
\caption{Input parameters and properties of the considered \BP{s} in each regime, with $M_1=125.09$~\gev and $v=246$~\gev. The masses $M_{2,3}$, the singlet vevs $v_{S,X}$ and the total width $\Gamma_{3}$ are given in \gev, while the production cross section $\sigma_{3}$ at $\sqrt{s}=3$~\tev is given in \fb. The doublet admixtures $\kappa_a=\mathcal{R}_{a1}$ follow from the mixing angles.}
\label{tab:bp_inputs}
\end{table}

Summing the three channels, the total rate is found to be largest at small $M_2$: all points with a total rate above $5$~\fb have $M_2 \lesssim 290$~\gev, and in regime (III) almost one-third of the allowed points exceed $1$~\fb. The three channels are thus complementary: $h_1h_1$ probes the whole parameter space, $h_2h_2$ provides the largest rates for a light $h_2$, and $h_1h_2$ gives access to the regime (II) region, as illustrated by the \BP{s}. 

In light of the above considerations, we list in Table~\ref{tab:bp_inputs} all the input parameters for each \BP, together with the resulting doublet admixtures $\kappa_a$, the total width $\Gamma_3$ and the production cross section $\sigma_3$. These BPs are used throughout the rest of this work and serve as reference scenarios for the signal and background analysis presented in Section~\ref{sec:analysis}.

\subsection{Signal topologies and final states}
In the following, we investigate the final states through which the TRSM Higgs-to-Higgs decays could be observed at a MuC. To this end, we first combine the decays of $h_3$ and $h_2$ to classify the possible topologies arising from the process of Eq.~(\ref{eq:process}). These topologies and their rates are listed in Table~\ref{tab:topologies}, where $B_2 \equiv \BR{h_2 \to h_1h_1}$. 
\begin{table}[h]
\centering
\begin{adjustbox}{max width=\columnwidth}
\begin{tabular}{lllc}
\Xhline{0.8pt} 
\addlinespace[0pt]
 &  Decay chain & Rate $\sigma_{T_i}$ &  \makecell{SM\\particles}\\
\Xhline{0.8pt} 
\addlinespace[0pt]
$T_1$: & $h_3 \to h_1h_1$ & $\sigma_3 B_{311}$ & $4$ \\
$T_2$: & $h_3 \to h_1h_2\,\,,h_2 \to \FSM$ & $\sigma_3 B_{312} (1-B_2)$ & $4$ \\
$T_3$: & $h_3 \to h_1h_2\,\,,h_2 \to h_1h_1$ & $\sigma_3 B_{312} B_2$ & $6$ \\
$T_4$: & $h_3 \to h_2h_2\,\,,h_2, h_2 \to \FSM,\FSM$ & $\sigma_3 B_{322} (1-B_2)^2$ & $4$ \\
$T_5$: & $h_3 \to h_2h_2\,\,, h_2, h_2 \to h_1h_1,\FSM$ & $\sigma_3 B_{322} 2B_2(1-B_2)$ & $6$ \\
$T_6$: & $h_3 \to h_2h_2\,\,, h_2, h_2 \to h_1h_1,h_1h_1$ & $\sigma_3 B_{322} B_2^2$ & $8$ \\
\Xhline{0.8pt} 
\addlinespace[0pt]
\end{tabular}
\end{adjustbox}
\caption{Signal topologies, their rates and number of the SM particles produced in the scalar decays. Here $B_{3ij} \equiv \BR{h_3 \to h_ih_j}$, and $\FSM$ denotes a pair of SM particles, such as $W^+W^-$, $ZZ$ or $b \bar b$. The factor 2 in $T_5$ accounts for the two possible assignments of the $h_2$ decays. The decays of $h_1$, which always proceed into $\FSM$ with SM branching ratios, are not shown, but are included in the number of SM particles.}
\label{tab:topologies}
\end{table}

\begin{figure}[!h]
\hspace*{1.2cm}
\includegraphics[width=0.75\columnwidth]{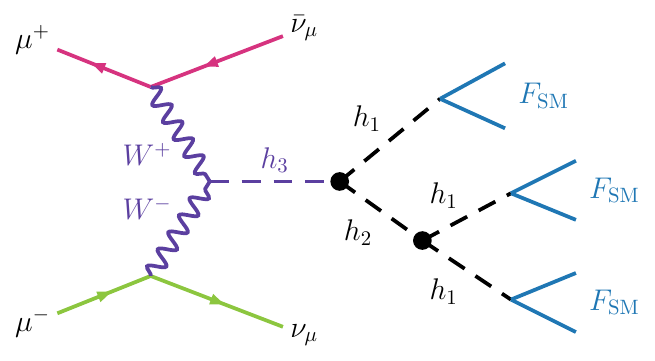}
\caption{Feynman diagram for the topology $T_3$: $h_3$ is produced through $W^+W^-$ fusion and decays via $h_3 \to h_1h_2$, followed by $h_2 \to h_1h_1$, each $h_1$ decaying into a pair of SM particles $F_{\rm SM}$. The black dots denote the trilinear scalar couplings $\lambda_{312}$ and $\lambda_{211}$.}
\label{fig:fig6}
\end{figure}

For instance, Fig.~\ref{fig:fig6} shows the topology $T_3$, in which the $h_2$ produced in the decay of $h_3$ further decays into a pair of $h_1$ states, leading to three $h_1$ in the final state.

\begin{figure*}[!t]
\hspace*{-0.3cm}
\includegraphics[width=\textwidth]{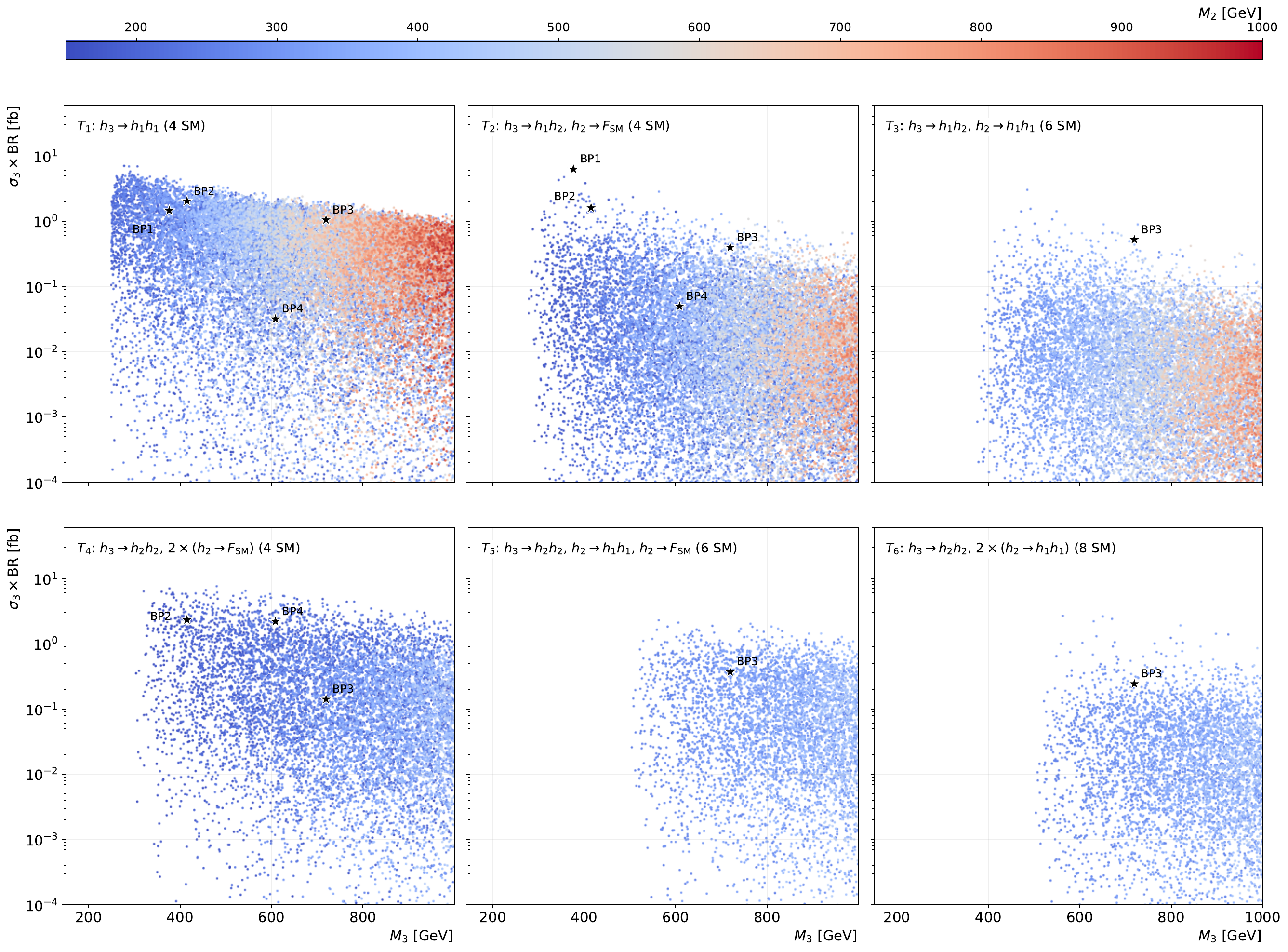}
\caption{Rates $\sigma_{T_i}$ of the six signal topologies $T_1$\text{--}$T_6$ defined in Table~\ref{tab:topologies}, at $\sqrt{s}=3$~\tev, as a function of $M_3$. No specific final state is selected: the decays of $h_1$ and the decays $h_2 \to \FSM$ are inclusive over all SM channels. The colour code indicates $M_2$, and the stars indicate the \BP{s} for which the corresponding topology is open.}
\label{fig:fig7}
\end{figure*}

We then compute the rate of each topology over the allowed parameter space. Fig.~\ref{fig:fig7} displays these rates as a function of $M_3$, with the colour code indicating $M_2$. At this stage, the rates are inclusive, \ie summed over all decays of $h_1$ and over all decays $h_2 \to \FSM$, so that each panel gives the total rate of the corresponding topology before any specific final state is selected. 

The colour pattern directly reflects the kinematic constraints. The topology $T_1$ is open over the whole mass range, $150 \lesssim M_2 \lesssim 990$~\gev, and is the most generic one, with many points exceeding $1$~\fb. In contrast, the topologies involving the cascade $h_2 \to h_1h_1$, namely $T_3$, $T_5$ and $T_6$, require $M_2>2M_1$, while $T_4$, $T_5$ and $T_6$ further require $M_3>2M_2$. For $M_3 \leq 1$~\tev, the last three are therefore confined to $M_2 \lesssim 500$~\gev, and $T_5$ and $T_6$ only appear for $M_3 \gtrsim 500$~\gev, in a narrow band $250 \lesssim M_2 \lesssim 500$~\gev.

Within regime (IV), the branching ratio $\BR{h_2 \to h_1h_1}$ typically lies between $0.2$ and $0.4$. As a consequence, the $h_2h_2$ rate is shared between $T_4$, $T_5$ and $T_6$ with typical fractions of about $50\%$, $40\%$ and $10\%$, which explains why the eight-particle topology $T_6$ is the most suppressed, with rates rarely exceeding $1$~\fb. The largest rates beyond $T_1$ are thus obtained in $T_4$, which is dominated by light $h_2$ states ($M_2 \simeq 150\text{--}430$~\gev), and reaches up to about $7$~\fb. Finally, $T_2$ and $T_3$ inherit the suppression of the $h_1h_2$ channel, so that only \BP1 and a small number of points yield sizeable rates. The multi-Higgs topologies $T_5$ and $T_6$ are populated only by regime (IV) points such as \BP3, which there provides a unique handle on the cascade $h_3 \to h_2h_2 \to 4h_1$ \cite{Papaefstathiou:2026sfv}.

So far, the discussion has been restricted to the inclusive rates of Fig.~\ref{fig:fig7}, which characterise the topologies but not yet what is actually observed in a detector. The experimental signatures are, instead, set by the exclusive final states, whose rates follow from the inclusive ones by including the SM branching ratios of $h_1$ and $h_2$. Since $h_1$ decays predominantly into $b\bar b$ and $W^+W^-$, the topology $T_1$, for instance, leads to the $4b$ and $2b\,2W$ final states in about $34\%$ and $24\%$ of the cases, respectively, while $h_2 \to \FSM$ proceeds mainly into $W^+W^-$ and, to a lesser extent, $ZZ$. Since a given final state generally receives contributions from several topologies, its rate is obtained by summing over all of them. The leading final states obtained in this way for the four \BP{s} are summarised in Table~\ref{tab:bp_finalstates}, together with the branching ratios of $h_2$, which determine how the $h_2$-initiated topologies populate them.

To make these general features more concrete, we now turn to the \BP{s}, whose topology rates can be read off Fig.~\ref{fig:fig7}. Starting with \BP1, it yields the largest $T_2$ rate of the whole scan, $6.3$~\fb, as $h_3 \to h_1h_2$ accounts for about half of its decays. Since $h_2$ decays mainly into $W^+W^-$, the dominant final state is $2b\,2W$, with a rate of $3.1$~\fb. \BP2 shows instead a more balanced pattern, with comparable rates of $1.6\text{--}2.3$~\fb in $T_1$, $T_2$ and $T_4$. Its almost exclusive decay $h_2 \to W^+W^-$ makes $4W$ the leading final state, with $2.5$~\fb, followed by $2b\,2W$. 

In contrast to these two points, \BP3 is the only \BP{} for which $h_2 \to h_1h_1$ is kinematically open, and hence the only one present in all six panels. Since $\BR{h_2 \to h_1h_1}=0.57$ is here above its typical value, the multi-Higgs topologies are enhanced: the triple-Higgs cascade $T_3$ reaches $0.52$~\fb and the quadruple-Higgs cascade $T_6$ $0.24$~\fb. As a result, besides the $2b\,2W$ and $4b$ final states, \BP3 populates the high-multiplicity final states $4b\,2W$ and $6b$, with rates of $0.20$ and $0.11$~\fb, arising mainly from $T_3$, while $T_6$ leads to eight-particle final states such as $8b$ with smaller rates. \BP3 thus provides a unique handle on the multi-Higgs cascades $h_3 \to h_1h_2 \to 3 h_1$ and $h_3 \to h_2h_2 \to 4 h_1$. All three points lie below the current LHC sensitivity, with $\sigma/\sigma^{\rm obs}_{95\%} \simeq 0.2\text{--}0.4$ for $h_3$.

Unlike \BP1--\BP3, \BP4 escapes the LHC searches by more than two orders of magnitude. Its doublet admixture, $\kappa_3^2=0.013$, is moderate, but the large trilinear coupling $\lambda_{322}/v \simeq 6.29$ drives $\BR{h_3 \to h_2h_2}$ to $0.92$, so that the decays $h_3 \to W^+W^-$ and $ZZ$ targeted by the LHC searches are reduced to $\BR{h_3 \to VV} \simeq 3.5\%$. At the same time, $h_2$ is almost a pure singlet, with $\kappa_2^2 \simeq 6\times10^{-4}$, and is therefore not produced directly at a significant rate. Consequently, $\sigma/\sigma^{\rm obs}_{95\%} \simeq 9\times10^{-3}$ for $h_3$ and $3\times10^{-3}$ for $h_2$. At a MuC, however, $h_3 \to h_2h_2$ followed by $h_2 \to W^+W^-$ yields an almost pure $4W$ final state with a rate of $2.0$~\fb, comparable to the leading final states of the other BP{s}. This illustrates how the Higgs-to-Higgs decays that hide $h_3$ from the conventional LHC searches become its discovery channel at a MuC.
\begin{table}[!h]
\centering
\begin{tabular*}{\columnwidth}{@{\extracolsep{\fill}}lcccc}
\Xhline{0.8pt} 
& \BP1 & \BP2 & \BP3 & \BP4 \\
\Xhline{0.8pt} 
\addlinespace[0pt]
\multicolumn{5}{l}{Branching ratios of $h_2$} \\
\Xhline{0.8pt} 
$\BR{h_2 \to W^+W^-}$ & 0.74 & 0.95 & 0.30 & 0.95 \\ 
$\BR{h_2 \to ZZ}$ & 0.26 & 0.04 & 0.13 & 0.03 \\ 
$\BR{h_2 \to h_1h_1}$ & -- & -- & 0.57 & -- \\ 
\Xhline{0.8pt} 
\multicolumn{5}{l}{Final state rates [\fb]} \\
\Xhline{0.8pt} 
\addlinespace[0pt]
$4W$        & 1.03              & \textbf{2.50}      & 0.17                  & \textbf{2.01} \\
$2b\,2W$ & \textbf{3.08} & 1.43                    & \textbf{0.42}     & 0.07 \\
$4b$         & 0.51              & 0.71                    & 0.36                  & 0.01 \\
$2b\,2Z$  & 0.95              & 0.04                    & 0.07                  & -- \\
$2W\,2Z$ & 0.34              & 0.18                    & 0.08                 & 0.14 \\
$4b\,2W$ & --                   & --                         & 0.20                 & -- \\
$6b$          & --                   & --                        & 0.11                  & -- \\
$8b$          & --                  & --                          & 0.03                 & -- \\
\Xhline{0.8pt} 
\end{tabular*}
\caption{Branching ratio of $h_2$ and rates of the main exclusive final states for the \BP{s} at $\sqrt{s}=3$~\tev, summed over all topologies of Table~\ref{tab:topologies}. The leading final state of each \BP{} is shown in bold. Here $W$ denotes on- or off-shell $W$ bosons, only the dominant decays $h_1 \to b \bar b,\, W^+W^-$ and $h_2 \to W^+W^-,\, ZZ,\,h_1h_1$ are considered, and a dash indicates a vanishing or negligible rate.}
\label{tab:bp_finalstates}
\end{table}

\section{Signal-background analysis}
\label{sec:analysis}
In the following, we assess the discovery potential of the MuC for the Higgs-to-Higgs decay of $h_3$ by means of a detector-level analysis of signal and background events. As shown in Table~\ref{tab:bp_finalstates}, the $2b\,2W$, $4b$ and $4W$ final states carry the largest rates across the considered \BP{s}, while those of \BP3 offer a distinctive probe of the multi-Higgs cascades, although with smaller rates. We therefore focus on two \BP{s} that probe complementary regions of the parameter space: i) \BP1 where the asymmetric decay $h_3 \to h_1h_2$ occurs, followed subsequently by $h_1 \to b\bar b$ and $h_2 \to W^+W^-$, and we consider the leptonic decays of both $W$ bosons, which lead to the final state $b\bar b\,\ell^+\ell^-+E_T^{\rm miss}$, with $\ell=e,\mu$. ii) \BP3, the only point where the cascade $h_3\to h_1h_2 \to 3h_1$ is open; the decays of the three $h_1$ states into $b\bar b$ then lead to a multi-$b$ final state with missing transverse energy. The $4W$ final state, which dominates for \BP2 and \BP4, requires the simulation of high-multiplicity electroweak backgrounds, such as $\nu_\mu\bar\nu_\mu W^+W^-W^+W^-$, and its dedicated study is left for future work.  
\begin{figure*}[!ht]
\includegraphics[width=1.02\textwidth]{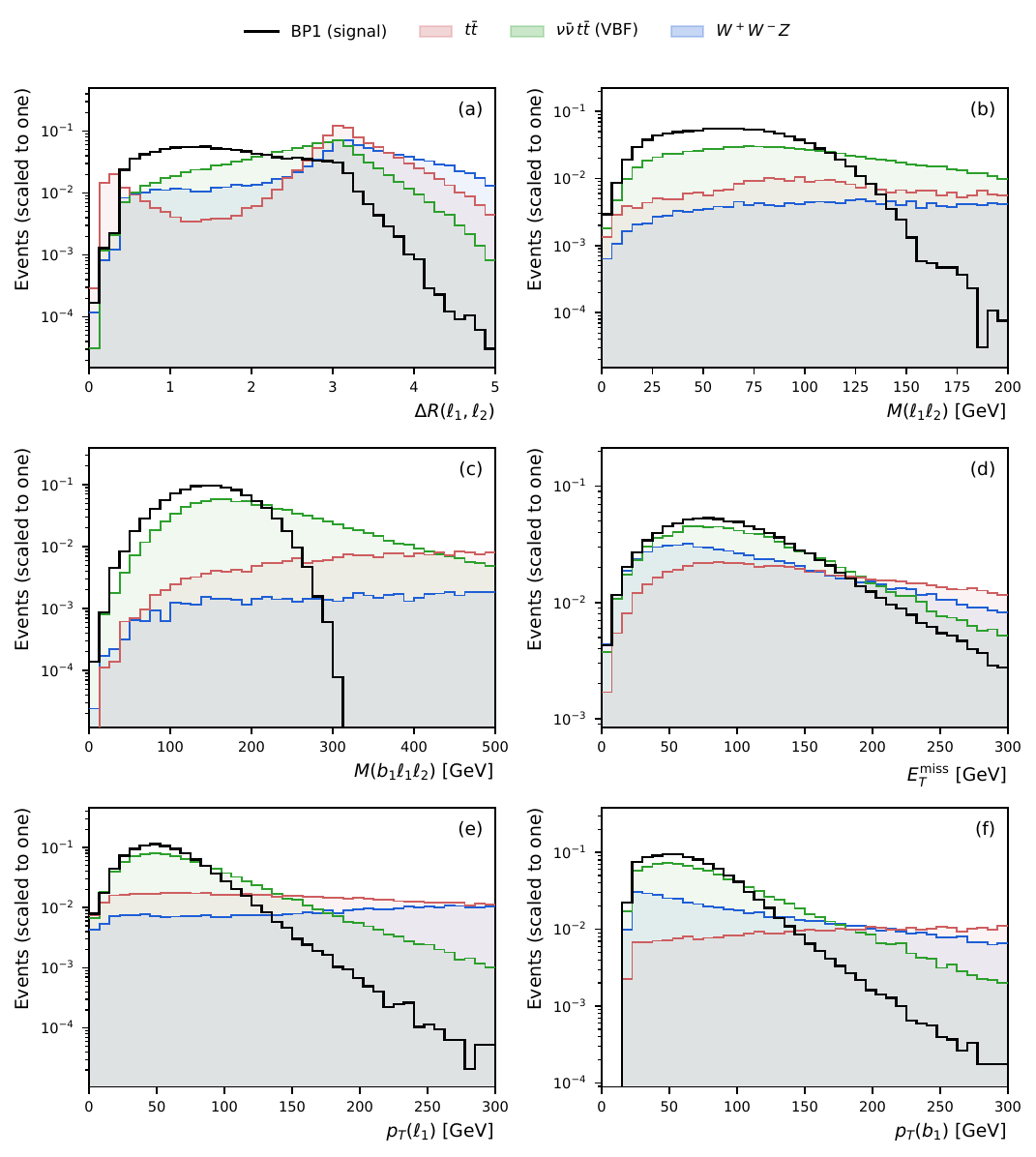}
\caption{Normalised kinematic distributions for \BP1 in the final state $b\bar b\, \ell^+\ell^-+E_T^{\rm miss}$, showing the angular separation between the two leptons $\Delta R(\ell_1,\ell_2)$  (a), the invariant masses of the dilepton system $M(\ell_1\ell_2)$ (b) and of the leading $b$-jet and the two leptons $M(b_1\ell_1 \ell_2)$ (c), the missing transverse energy $E_T^{\rm miss}$ (d), and the transverse momenta of the leading lepton $p_T(\ell_1)$ (e) and of the leading $b$-jet $p_T(b_1)$ (f), at the $3$~\tev MuC.}
\label{fig:fig8}
\end{figure*}

Signal and background events are generated at leading order with \texttt{MadGraph5\_aMC@NLO}~\cite{Alwall:2014hca} at $\sqrt{s}=3$~\tev. For the signal, we use the UFO model of the TRSM implemented with \texttt{FeynRules}~\cite{Alloul:2013bka}, whose input parameters are set to the values of Table~\ref{tab:bp_inputs}, and the total widths of the scalars are computed internally by \texttt{MadGraph5\_aMC@NLO}; for the considered \BP{s}, these widths agree with those obtained with \texttt{ScannerS} within a few per cent. For each sample, $10^5$ events are generated with the following parton-level requirements: $p_T>10$~\gev and $|\eta|<2.5$ for leptons, $p_T>20$~\gev and $|\eta|<2.5$ for jets, and $\Delta R>0.4$ between any pair of leptons and jets, with $\Delta R=\sqrt{(\Delta\eta)^2+(\Delta\phi)^2}$. These requirements are also applied to the decay products of the resonances. The parton-level events are passed to \texttt{Pythia\,8}~\cite{Bierlich:2022pfr} for parton showering, hadronisation and hadron decays, with multiple parton interactions switched off. The detector response is simulated with \texttt{Delphes\,3}~\cite{deFavereau:2013fsa} using the MuC detector card, which provides a target parametrisation of the detector performance \cite{Bartosik:2020xwr}. Jets are tagged as $b$-jets with an efficiency of $70\%$, while the misidentification rates of charm and light-flavour jets range from about $1$ to $7\%$ and from $0.1$ to $1\%$, respectively, depending on the jet energy and pseudorapidity \cite{CLICdp:2014btag}. Jets are reconstructed with the anti-$k_T$ algorithm~\cite{Cacciari:2008gp} with a radius parameter $R=0.4$. The event selection and the analysis of the reconstructed events are performed with \texttt{MadAnalysis\,5}~\cite{Conte:2012fm}.

All event yields are normalised to an integrated luminosity of $\mathcal{L}=1$~\abm, the baseline target of a $3$~\tev MuC \cite{InternationalMuonCollider:2024jyv}. The sensitivity of each channel is quantified by the statistical significance 
\begin{equation}
\label{eq:significance}
\mathcal{Z}=\frac{N_S}{\sqrt{N_S+N_B}}=\sqrt{\mathcal{L}}\,\frac{\sigma_S}{\sqrt{\sigma_S+\sigma_B}},
\end{equation}
where $N_S$ and $N_B$ are the numbers of the signal and background events remaining after all selection cuts, while $\sigma_S$ and $\sigma_B$ denote the signal and background cross sections, respectively.

\subsection{\BP1: the $b\bar b\,\ell^+\ell^-+E_T^{\rm miss}$ final state}
\label{sec:analysis_BP1}
The signal consists of $\mu^+\mu^- \to \nu_\mu\bar\nu_\mu h_3$ with $h_3 \to h_1h_2$, $h_1 \to b\bar b$ and $h_2 \to W^+W^- \to \ell^+\nu_\ell\,\ell^-\bar\nu_\ell$. The dominant SM backgrounds leading to the same final state are:
\begin{enumerate}[label=\roman*)]
\item $\mu^+\mu^- \to t\bar t$, with $t\to W^+b$, $\bar t \to W^- \bar b$ and $W^\pm \to \ell^\pm\nu$;
\item $\mu^+\mu^- \to \nu_\mu\bar\nu_\mu t\bar t$ through VBF, with the same top-quark decays;
\item $\mu^+\mu^- \to W^+W^-Z$, with $W^\pm \to \ell^\pm\nu$ and $Z \to b\bar b$.
\end{enumerate}

Fig.~\ref{fig:fig8} displays the normalised distributions of the most discriminating observables for \BP1 and the dominant SM backgrounds, namely $t\bar t$ production, $\nu_\mu\bar\nu_\mu t\bar t$ production through VBF, and $W^+W^-Z$ production with $Z \to b\bar b$. Since $h_3$ is light compared with the collision energy, its decay products are soft: the transverse momenta of the leading lepton and of the leading $b$-jet peak at about $50$~\gev, whereas the $s$-channel $t\bar t$ and $W^+W^-Z$ backgrounds, produced at $\sqrt{s}=3$~\tev, yield much harder objects. The two leptons, which originate from the decay chain $h_2 \to W^+W^- \to \ell^+\nu_\ell\,\ell^-\bar\nu_\ell$, are emitted close to each other, with an angular separation peaking around $\Delta R(\ell_1,\ell_2) \simeq 1$\text{--}$1.5$, while those of the backgrounds are predominantly back-to-back, with $\Delta R(\ell_1,\ell_2) \simeq 3$. Correspondingly, the dilepton invariant mass of the signal remains below about $140$~\gev. The most distinctive feature is provided by the invariant mass of the visible decay products, $M(b_1 \ell_1 \ell_2)$: since part of the energy of $h_3$ is carried away by neutrinos, this quantity is bounded from above by $M_3$, and the signal distribution indeed ends sharply below about $300$~\gev, whereas the backgrounds extend to much larger values. 
\onecolumngrid
\vspace{0.5cm}
\noindent\begin{minipage}{\textwidth}
\centering
\renewcommand{\arraystretch}{1.2}
\begin{tabular*}{\textwidth}{@{\extracolsep{\fill}}lcccc}
\hline\hline
\multirow{2}{*}{Cuts}
& \multirow{2}{*}{Signal (\BP1)}
& \multicolumn{3}{c}{Backgrounds} \\
\cline{3-5}
& & $t\bar t$ & $\nu_\mu\bar\nu_\mu t\bar t$ (VBF) & $W^+W^-Z$ \\
\hline\hline
Basic cuts                                  & 0.1246 & 0.8028                & 0.1978 & 0.1340 \\
$N(b)\geq1$                                 & 0.0983 & 0.7050                & 0.1600 & 0.0951 \\
$0.4<\Delta R(\ell_1,\ell_2)<3$             & 0.0580 & 0.0890                & 0.0686 & 0.0184 \\
$M_{\ell_1\ell_2}<120$~GeV                  & 0.0557 & 0.0287                & 0.0472 & $3.86\times10^{-3}$ \\
$M_{b_1\ell_1\ell_2}<380$~GeV               & 0.0557 & 0.0146                & 0.0465 & $1.14\times10^{-3}$ \\
$p_T(\ell_1)<120$~GeV                       & 0.0530 & $9.55\times10^{-3}$   & 0.0428 & $3.85\times10^{-4}$ \\
$p_T(b_1)<120$~GeV                          & 0.0487 & $1.57\times10^{-3}$   & 0.0340 & $1.53\times10^{-4}$ \\
$E_T^{\rm miss}<200$~GeV                    & 0.0461 & $6.74\times10^{-4}$   & 0.0312 & $9.78\times10^{-5}$ \\
\hline
Total selection efficiency                  & 37.00\% & 0.084\%              & 15.77\% & 0.073\% \\
\hline\hline
\end{tabular*}
\captionof{table}{Cross sections (in fb) of the signal \BP1 and of the SM backgrounds after successive selection cuts at $\sqrt{s}=3$~TeV. The last row gives the total selection efficiency of each process, relative to its cross section after the basic cuts.}
\label{tab:cutflow_BP1}
\end{minipage}
\vspace{0.3cm}
\twocolumngrid

Guided by these distributions, we apply the selection cuts listed in Table~\ref{tab:cutflow_BP1}. We first require at least one $b$-tagged jet: requiring two $b$-tagged jets would retain only a small fraction of the signal, owing to the $b$-tagging efficiency, without a corresponding gain in background rejection. The angular cut $0.4<\Delta R(\ell_1,\ell_2)<3$ then exploits the collimation of the signal leptons and removes most of the back-to-back lepton pairs of the $t\bar t$ background. The upper cuts $M_{\ell_1 \ell_2}<120$~\gev and $M_{b_1 \ell_1 \ell_2}<380$~\gev, the latter being set just above $M_3$, retain essentially all the signal events while suppressing the backgrounds with a large invariant mass. Finally, the upper cuts on $p_T(\ell_1)$, $p_T(b_1)$ and $E_T^{\rm miss}$ exploit the soft kinematics of the signal and further reduce the $s$-channel backgrounds.

The cut flow shows that the selection retains $37\%$ of the signal, while the $t\bar t$ and $W^+W^-Z$ backgrounds are reduced by more than three orders of magnitude, with total efficiencies below $0.1\%$. In contrast, the $\nu_\mu\bar\nu_\mu t\bar t$ background keeps $15.8\%$ of its events: being produced through VBF, like the signal, it shares its soft kinematics and missing transverse energy, and thus constitutes the irreducible background of this channel, accounting for about $97\%$ of the remaining background. 
\begin{table}[!h]
\centering
\renewcommand{\arraystretch}{1.3}
\begin{tabular*}{\columnwidth}{@{\extracolsep{\fill}}lccc}
\hline\hline
$\mathcal{L}$ [ab$^{-1}$] & 0.5 & 1 & 1.5 \\
\hline
$\mathcal{Z}$ (\BP1) & 3.69 & 5.22 & 6.39 \\
\hline\hline
\end{tabular*}
\caption{Statistical significance $\mathcal{Z}$ of \BP1, defined in Eq.~(\ref{eq:significance}), after all selection cuts of Table~\ref{tab:cutflow_BP1}, for integrated luminosities of $0.5$, $1$ and $1.5$~ab$^{-1}$.}
\label{tab:significance_BP1}
\end{table}

For an integrated luminosity of $1$~\abm, the selection yields $N_S \simeq 46$ signal and $N_B \simeq 32$ background events, corresponding to a statistical significance of $\mathcal{Z} \simeq 5.2$ according to Eq.~(\ref{eq:significance}). As shown in Table~\ref{tab:significance_BP1}, the significance scales as $\sqrt{\mathcal{L}}$, and a $5\sigma$ discovery of \BP1 requires about $0.92$~\abm, which lies within the baseline integrated luminosity of a $3$~\tev MuC, while evidence at the $3\sigma$ level is already reached with about $0.33$~\abm.

\begin{figure*}[!t]
\hspace*{-0.3cm}
\includegraphics[width=1.02\textwidth]{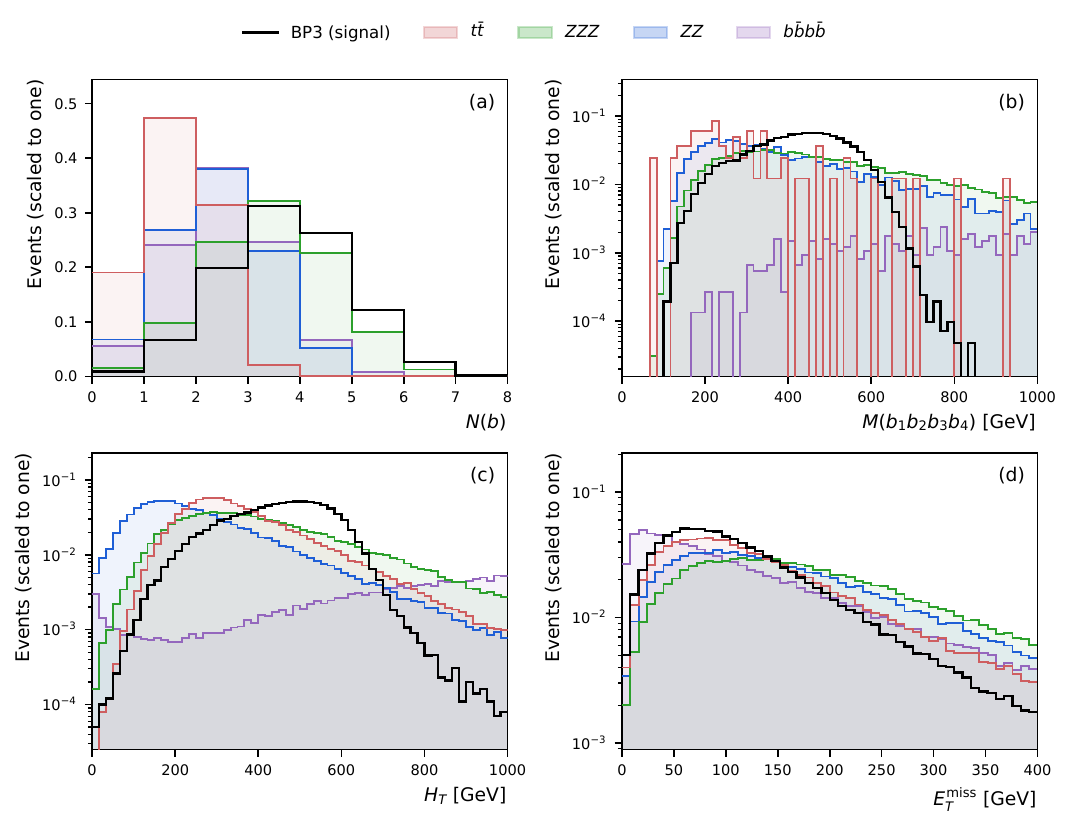}
\caption{Normalised kinematic distributions for \BP3 in the multi-$b$ final state, showing the $b$-jet multiplicity $N(b)$ (a), the invariant mass of the four leading $b$-jet $M(b_1b_2b_3b_4)$ (b), the scalar sum of the jet transverse momenta $H_T$ (c) and the missing  transverse energy $E_T^{\rm miss}$ (d), at the $3$~\tev MuC.}
\label{fig:fig9}
\end{figure*}

We emphasise that this estimate neglects systematic uncertainties, as well as the pileup and beam-induced background specific to a MuC. Further improvements could be achieved by reconstructing the $h_1 \to b\bar b$ resonance in events with two $b$-tagged jets, or by employing multivariate techniques that exploit the correlations between the kinematic observables, in particular against the irreducible $t\bar t$ background.

\subsection{\BP3: the multi-$b$ final state}
\label{sec:analysis_BP3}
In contrast to \BP1, whose signature relies on leptons and missing transverse energy, \BP3 gives rise to an almost fully hadronic final state. The cascade $h_3 \to h_1 h_2 \to 3h_1$, with all three $h_1$ states decaying into $b\bar b$, produces six $b$ quarks at parton level, so that the signal is characterised above all by a large number of $b$-jets. The relevant SM backgrounds in this channel are 
\begin{enumerate}[label=\roman*)]
\item $\mu^+\mu^- \to t\bar t$, with $t \to W^+ b$ and $ W^\pm \to jj$;  
\item $\mu^+\mu^- \to \nu_\mu\bar\nu_\mu ZZZ$ through VBF, with $Z \to b\bar b$; 
\item $\mu^+\mu^- \to \nu_\mu\bar\nu_\mu ZZ$ through VBF, with $Z \to b\bar b$;
\item $\mu^+\mu^- \to b\bar b b\bar b$.
\end{enumerate}
The first two processes share the forward neutrinos and the soft kinematics of the signal, whereas the last two are produced in the $s$-channel at $\sqrt{s}=3$~\tev. In all cases, $b$-jets beyond the parton-level $b$ quarks arise from mistagged light or charm jets. Other VBF processes leading to four $b$-jets, such as $\nu_\mu\bar\nu_\mu Zh_1$ and $\nu_\mu\bar\nu_\mu h_1h_1$, have smaller cross sections and similar kinematics to $\nu_\mu\bar\nu_\mu ZZ$, and are expected to modify the residual background only moderately.

The normalised distributions of the most discriminating observables are displayed in Fig.~\ref{fig:fig9}. The $b$-jet multiplicity, shown in panel (a), confirms the expectation above: the signal contains on average about three $b$-tagged jets, and about $41\%$ of its events contain at least four. The $t\bar t$ background, which produces only two $b$ quarks, rarely exceeds two $b$-tagged jets, while the $ZZ$ and $b\bar b b\bar b$ backgrounds contain on average two $b$-tagged jets and reach four in only $5$--$7\%$ of the events. The $ZZZ$ background, with up to six $b$ quarks, is the only one whose multiplicity is comparable with that of the signal, but its cross section is about three orders of magnitude smaller than those of the other backgrounds.

The remaining distributions reflect the mass of $h_3$. The invariant mass of the four leading $b$-jets, $M_{4b} \equiv M(b_1b_2b_3b_4)$ in panel (b), has an average value of about $420$~\gev and falls steeply above about $650$~\gev, below the kinematic limit set by $M_3=719$~\gev. The backgrounds extend to much larger values; in particular, the $b\bar b b\bar b$ background, produced in the $s$-channel at $\sqrt{s}=3$~\tev, lies almost entirely above $1$~\tev. A similar pattern appears in the scalar sum of the jet transverse momenta, $H_T$, shown in panel (c): the signal peaks around $500$~\gev and is strongly suppressed above about $700$~\gev, since its total visible energy is bounded by $M_3$. 

\begin{table*}[!ht]
\centering
\renewcommand{\arraystretch}{1.2}
\begin{tabular*}{\textwidth}{@{\extracolsep{\fill}}lccccc}
\hline\hline
\multirow{2}{*}{Cuts}
& \multirow{2}{*}{Signal (\BP3)}
& \multicolumn{4}{c}{Backgrounds} \\
\cline{3-6}
& & $t\bar t$ & $ZZZ$ & $ZZ$ & $b\bar b b\bar b$ \\
\hline\hline
Basic cuts                       & $0.1193$ & $1.190$  & $3.15\times10^{-3}$ & $1.244$ & $0.207$ \\
$N(b)\geq4$                      & $0.0493$ & $9.8\times10^{-4}$  &  $1.0\times10^{-3}$ & $0.0661$ & $0.0154$ \\
$200<M_{4b}<600$~\gev    & $0.0460$ & $5.6\times10^{-4}$  & $6.2\times10^{-4}$ & $0.0453$ &  $3.0\times10^{-4}$ \\
$300<H_{T}<700$~\gev    & $0.0419$ & $3.8\times10^{-4}$  & $4.4\times10^{-4}$ & $0.0239$ & $2.9\times10^{-5}$ \\
$E_{T}^{\rm miss}<250$~\gev    & $0.0381$ & $2.5\times10^{-4}$  & $2.9\times10^{-4}$ & $0.0125$ &  $2.7\times10^{-5}$ \\
\hline
Total selection efficiency       & $31.9\%$ & $0.021\%$  &  $9.06\%$ & $1\%$ & $0.013\%$ \\
\hline\hline
\end{tabular*}
\caption{Cross sections (in fb) of the signal \BP3 and of the SM backgrounds after successive selection cuts in the multi-$b$ channel at $\sqrt{s}=3$~TeV. The last row gives the total selection efficiency of each process, relative to its cross section after the basic cuts.}
\label{tab:cutflow_BP3}
\end{table*}

Meanwhile, the $ZZ$ background peaks at low $H_T$ and the $b\bar b b\bar b$ background populates mainly the region above $1$~\tev. Finally, the missing transverse energy, as can be seen from panel (d), is softer for the signal than for the backgrounds, with an average of about $130$~\gev against $150$--$210$~\gev, which makes an upper cut on $E_T^{\rm miss}$ useful, in particular against the $ZZ$ background.

Guided by these distributions, we apply the selection summarised in Table~\ref{tab:cutflow_BP3}. The $b$-jet multiplicity is exploited first, by requiring at least four $b$-tagged jets. This requirement removes almost the entire $t\bar t$ background, which can pass it only through misidentified light or charm jets, together with more than $90\%$ of the $ZZ$ and $b\bar b b\bar b$ backgrounds, while retaining about $41\%$ of the signal. This fraction is sizeable, given that six reconstructed $b$-jets are rarely obtained, owing to the limited $b$-tagging efficiency and acceptance. The kinematics of the heavy scalar are exploited next. The window $200<M_{4b}<600$~\gev retains $93\%$ of the remaining signal and removes $98\%$ of the $b\bar b b\bar b$ events. The requirement $300<H_{T}<700$~\gev then suppresses the soft $ZZ$ events by about a factor of two, at a cost of only $9\%$ of the signal. Finally, the upper cut $E_T^{\rm miss}<250$~\gev further reduces the $ZZ$ background, while retaining $91\%$ of the signal.

After all cuts, $32\%$ of the signal survives, whereas the total background is reduced to $0.013$~\fb. It is dominated by $ZZ$ production, which accounts for about $96\%$ of it, the contributions of $t\bar t$, $ZZZ$ and $b\bar b b\bar b$ being at the level of $10^{-4}$~\fb or below. With $N_S \simeq 38$ signal and $N_B \simeq 13$ background events for $1$~\abm, the significance reaches $\mathcal{Z} \simeq 5.3$. As shown in Table~\ref{tab:significance_BP3}, a $5\sigma$ discovery would require about $0.88$~\abm, and evidence at the $3\sigma$ level about $0.32$~\abm.

\begin{table}[!h]
\centering
\renewcommand{\arraystretch}{1.3}
\begin{tabular*}{\columnwidth}{@{\extracolsep{\fill}}lccc}
\hline\hline
$\mathcal{L}$ [ab$^{-1}$] & 0.5 & 1 & 1.5 \\
\hline
$\mathcal{Z}$ (\BP3) & 3.77 & 5.33 & 6.52 \\
\hline\hline
\end{tabular*}
\caption{Statistical significance $\mathcal{Z}$ of \BP3, defined in Eq.~(\ref{eq:significance}), after all selection cuts of Table~\ref{tab:cutflow_BP3}, for integrated luminosities of $0.5$, $1$ and $1.5$~ab$^{-1}$.}
\label{tab:significance_BP3}
\end{table}

It is worth noting that \BP3 thus reaches a sensitivity comparable to that of \BP1, although its $h_3$ is about twice as heavy and its production cross section is about half as large.
The $b$-jet multiplicity provides a powerful first discriminant, since few SM processes produce four or more $b$-jets, while the mass of $h_3$, reflected in $M_{4b}$ and $H_T$, provides a second, independent one. The multi-$b$ channel therefore offers a clean probe of the multi-Higgs cascade and, through it, of the couplings $\lambda_{312}$ and $\lambda_{211}$. A further improvement could be obtained by pairing the $b$-jets into $h_1$ candidates: their reconstructed masses, clustered around $125$~\gev for the signal and around $m_Z$ for the dominant $ZZ$ background, would provide an additional handle against the residual background.
 
Finally, we assess the robustness of these results. Since the numbers of background events remaining after the selection are small, Eq.~(\ref{eq:significance}) provides only an approximate, and in fact conservative, estimate of the sensitivity. Using instead the Asimov significance~\cite{Cowan:2010js}, 
\begin{equation}
\label{eq:cowan-sig}
\mathcal{Z}_{\rm A}=\sqrt{2\left[(N_S+N_B)\ln\!\left(1+\frac{N_S}{N_B}\right)-N_S\right]} \eqcomma
\end{equation}
 we obtain $\mathcal{Z}_{\rm A} \simeq 6.9$ and $8.0$ for \BP1 and \BP3, respectively, at $1$~\abm. Conversely, assuming a systematic uncertainty of $10\%$ on the background normalisation, \ie $\mathcal{Z}=N_S/\sqrt{N_S+N_B+(0.1\,N_B)^2}$, the significances are reduced only to $4.9$ and $5.2$. The discovery potential of both \BP{s} is therefore robust against the statistical treatment and against moderate systematic uncertainties.

\section{Conclusion}
\label{sec:conc}
In this work, we have investigated the production of the heaviest scalar of the TRSM through $W^+W^-$ fusion at a $3$~\tev MuC, $\mu^+\mu^- \to \nu_\mu \bar\nu_\mu h_3$, followed by its Higgs-to-Higgs decays $h_3 \to h_1h_1$, $h_1h_2$ and $h_2h_2$, where $h_1$ is identified with the observed Higgs boson. The parameter space was scanned subject to theoretical constraints, electroweak precision observables, the LHC searches for additional scalars and the measured properties of the Higgs boson. The latter restrict the doublet admixture of $h_3$ to $\kappa_3^2 \leq 0.046$, which sets the overall size of the signal: the production cross section reaches about $17$~\fb, with a median of about $1$~\fb over the allowed points.

The Higgs-to-Higgs decays exhibit a rich pattern, organised by four kinematic regimes in the $(M_2,M_3)$ plane. The $h_1h_1$ channel is open over almost the entire parameter space, with a branching ratio close to $1/4$, and thus provides a universal signature. The $h_2h_2$ channel dominates whenever it is kinematically open, yielding the largest rates for a light $h_2$, whereas the $h_1h_2$ channel is generically suppressed and reaches sizeable rates only in a narrow region of the parameter space. The rates of the three channels are strongly correlated with the corresponding trilinear couplings, so that their measurement would provide direct access to the structure of the scalar potential. Combining the decays of $h_3$ and $h_2$, we have identified six signal topologies, leading to final states with up to eight SM particles, and defined four \BP{s} that illustrate their diversity. In particular, \BP4 escapes the current LHC searches by more than two orders of magnitude, since its large $h_3h_2h_2$ coupling suppresses the decay into gauge bosons, while it yields a sizeable $4W$ rate at a MuC. This illustrates how the Higgs-to-Higgs decays that hide $h_3$ at the LHC can become its discovery channel at a MuC.

A detector-level analysis of two \BP{s} with complementary signatures confirms the discovery potential of the MuC. For \BP1, the final state $b\bar b\,\ell^+\ell^-+E_T^{\rm miss}$ yields a significance of $5.2$ for an integrated luminosity  of $1$~\abm, the remaining background being dominated by the irreducible $\nu_\mu\bar\nu_\mu t\bar t$ production. For \BP3, the multi-$b$ final state arising from the cascade $h_3 \to h_1h_2 \to 3h_1$ reaches a significance of $5.3$ for the same luminosity: the requirement of at least four $b$-tagged jets, combined with the $M(b_1b_2b_3b_4)$ and $H_T$ windows, reduces the background to about $0.013$~\fb, dominated by $\nu_\mu\bar\nu_\mu ZZ$ production. Both \BP{s} can thus be discovered with about $0.9$\abm, within the baseline integrated luminosity of a $3$~\tev MuC.

Several extensions of this work are worth pursuing: a dedicated analysis of the $4W$ final state, which dominates for \BP2 and \BP4; the inclusion of beam-induced background and systematic uncertainties; the use of multivariate techniques and of $h_1\to b\bar b$ mass reconstruction; and the extension to a 10~\tev MuC, where the larger VBF cross section and luminosity would give access to a much wider region of the TRSM parameter space. 

\section*{Acknowledgments}
The authors would like to thank their collaborators for fruitful discussions and valuable suggestions throughout this work.

\appendix

\section{Higgs-to-Higgs rates and trilinear couplings}
\label{app:couplings}

\begin{figure*}[!t]
\hspace*{-0.1cm}
\includegraphics[width=1.02\textwidth]{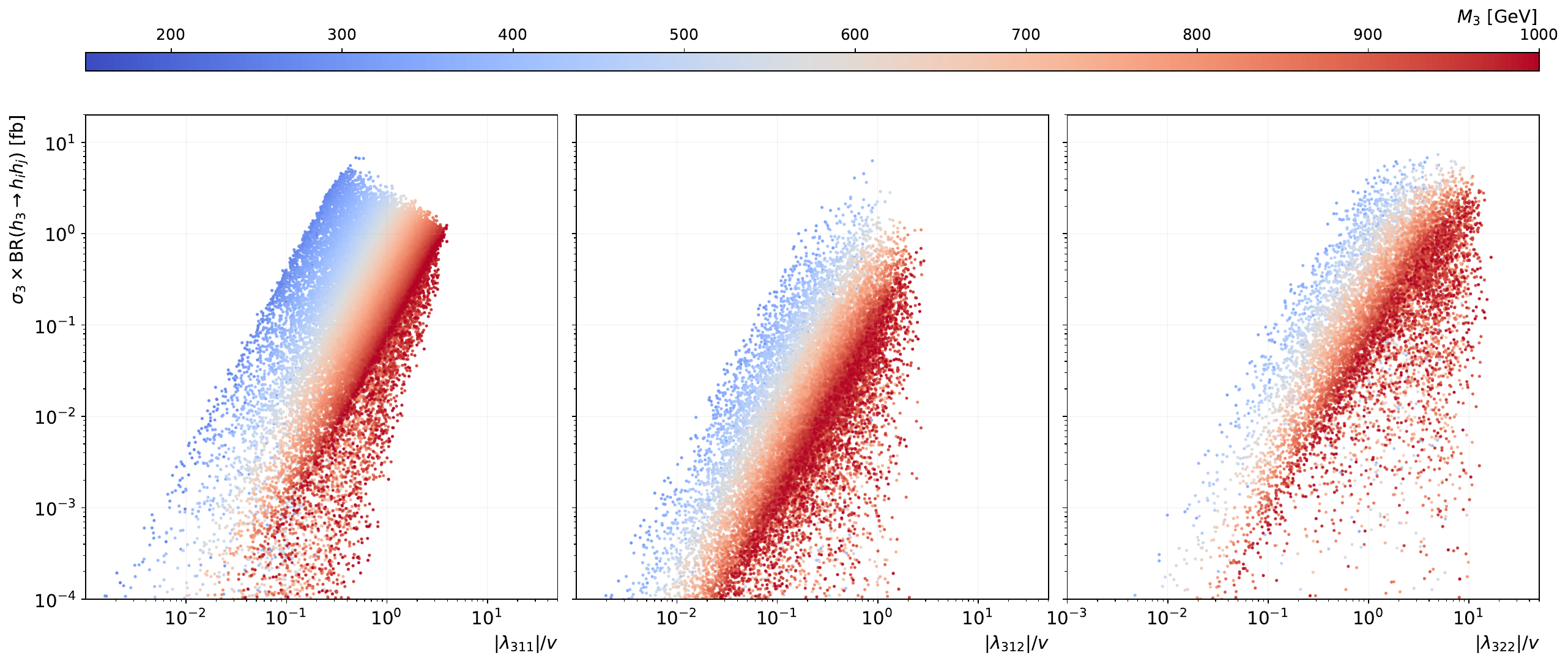}
\caption{Higgs-to-Higgs rates $\sigma_3\times\BR{h_3\to h_ih_j}$ at $\sqrt{s}=3$~TeV as a function of the trilinear couplings normalised to the electroweak scale, $|\lambda_{311}|/v$ (left), $|\lambda_{312}|/v$ (middle) and $|\lambda_{322}|/v$ (right), with $v \simeq 246$~\gev. Only points for which the corresponding channel is kinematically open are shown, and the colour code indicates $M_3$.}
\label{fig:fig10}
\end{figure*}

Fig.~\ref{fig:fig10} displays the rates $\sigma_3\times\BR{h_3\to h_ih_j}$ as functions of the corresponding trilinear couplings $|\lambda_{3ij}|$, with the colour code indicating $M_3$. In each channel, the rate grows approximately as $\lambda_{3ij}^2$, reflecting the scaling of the partial width. At fixed coupling, the spread of the points originates from the variation of $\kappa_3^2$ and from the mass dependence of both the production cross section and the partial width: lighter $h_3$ states yield systematically larger rates.

\bibliographystyle{apsrev4-2}
\bibliography{main} 
\end{document}